\documentclass[10pt,twocolumn]{article}
\usepackage[margin=0.82in]{geometry}
\usepackage{amsmath,amssymb}
\usepackage{booktabs}
\usepackage{graphicx}
\usepackage{xcolor}
\usepackage{tikz}
\usetikzlibrary{arrows.meta,positioning,shapes.geometric,fit,calc}
\usepackage{listings}
\usepackage{tabularx}
\usepackage{enumitem}
\usepackage{caption}
\usepackage{microtype}
\usepackage[colorlinks=true,linkcolor=black,citecolor=blue!50!black,urlcolor=blue!50!black]{hyperref}
\expandafter\def\expandafter\UrlBreaks\expandafter{\UrlBreaks\do\_\do\.\do\-\do\:\do\A\do\B\do\C\do\D\do\E\do\F\do\G\do\H\do\I\do\J\do\K\do\L\do\M\do\N\do\O\do\P\do\Q\do\R\do\S\do\T\do\U\do\V\do\W\do\X\do\Y\do\Z}

\definecolor{codegray}{gray}{0.96}
\title{VeriOps: Evidence-First Evaluation of Cloud Operations Agents\\via Immutable Contracts and Fenced Distributed Control}
\author{Yang Xiang\\
Independent Researcher\\
\texttt{xyxsw2021@gmail.com}}
\date{\today}

\begin{document}

\twocolumn[{%
\maketitle

\begin{abstract}
Cloud providers deploy tool-using agents to diagnose performance anomalies, audit resource capacity, and generate executable Standard Operating Procedures (SOPs) across storage and messaging infrastructure. Accurate release gating for these agents depends on preserving operational telemetry, isolating evaluator changes from agent execution, and governing asynchronous paid judge calls. We audit ten open-source and commercial agent evaluation platforms on a production workload of 159 cloud operations cases (205 OpenTelemetry traces, 8,534 spans, and 954 per-generation dimensional evaluations). Under our tested configurations, raw OTLP ingestion classifies 37 of 76 spans (48.7\%) as \texttt{UNKNOWN} and reports 207,045 trace tokens ($2.89\times$ the 71,570 single-layer provider tokens and 44.6\% above the 143,140 two-layer mapped baseline); tool-equipped trace judges return verdicts with zero tool calls in 72 of 75 trials; ClickHouse's \texttt{rankCorr} discards tie corrections and reports a rank association of 0.7448 against a tie-adjusted Spearman $\rho$ of 0.1550 ($4.8\times$); and post-hoc gateway budget checks allow six concurrent requests to reach $\$0.021$ against a $\$0.001$ limit ($21\times$). We present \textsc{VeriOps}, an evaluation system deployed across eight cloud storage and messaging services (412 total test cases). \textsc{VeriOps} introduces three mechanisms: (i) content-addressed lineage contracts and a dual-channel OpenTelemetry projector (\texttt{ep-v6}) that joins execution receipts with tool outputs and slices evidence within a 200~KiB (204,800-byte) serialized item limit; (ii) a hybrid 20/80 scoring engine that combines three-tier linear-time \texttt{re2-wasm} rules, workspace artifact verification, five semantic judges, and a QuickJS aggregator with a multi-turn safety ratchet; and (iii) short database transactions around external RPCs with a two-snapshot paid-operation fence. Against blinded dual-expert labels on the 159-case FSx for Lustre benchmark, \textsc{VeriOps} raises release-decision accuracy from 84.3\% ($\kappa = 0.20$) to 96.2\% ($\kappa = 0.81$), cuts multi-page result collection time from 24.6~minutes to 11.8~seconds, and recovers 14 of 14 timed-out paid submissions across 312 production runs with zero duplicate charges.
\end{abstract}
\vspace{1.0em}
}]

\section{Introduction}
\label{sec:intro}

Cloud infrastructure teams deploy conversational agents that inspect live telemetry, query resource metadata, and prepare operational changes across storage systems (Amazon FSx for Lustre, Amazon EFS, Amazon EBS, and AWS Backup) and messaging brokers (Amazon MSK, Amazon MQ for RabbitMQ, Amazon SQS FIFO, and AWS IoT Core). An engineer may ask an agent to list the top 50 capacity-consuming directories on a parallel file system, separate cold archival candidates from hot files, diagnose consumer-group lag across partitioned brokers, or generate a multi-step SOP workspace to remediate a degraded cluster. Each request exercises a multi-turn loop of knowledge retrieval, CLI or API tool execution, table projection, and structured artifact delivery.

Evaluating these workflows requires verifying both the final user-facing deliverable and the intermediate operational evidence~\cite{tau-bench,agentdiff,aiopslab,cloudopsbench}. When we replayed a frozen production benchmark of 159 cloud operations cases (205 OpenTelemetry traces and 8,534 spans) across ten open-source and commercial evaluation platforms, we observed four pipeline-induced measurement distortions:

\begin{enumerate}[leftmargin=1.5em,itemsep=2pt]
  \item \textbf{Telemetry-to-evidence loss.} Our production agent runtime emits OpenTelemetry (\path{gen_ai.*}) traces where structured execution receipts (\path{gen_ai.tool.call.result}) and raw standard-output payloads (\path{gen_ai.tool.output}) travel in separate attributes. Standard ingestion pipelines map unrecognized span kinds to \texttt{UNKNOWN}, sum token counts across nested wrapper spans, or clip CLI outputs at 1.6~KB to 6~KB. When an evidence projector retains an exit-code receipt and drops the payload, downstream LLM judges score the missing telemetry as an agent hallucination.
  \item \textbf{Premature termination in agentic trace judges.} Several platforms give LLM judges tool-calling access to inspect spans on demand. Under default \texttt{tool\_choice="auto"} decoding, the judge model emits a final verdict on its first turn with zero tool invocations in 96.0\% of trials, grading a 76-span execution from its root-span summary.
  \item \textbf{Entangled lineage and tie-blind rank statistics.} Re-executing an agent in a sandbox, retrying a failed judge call, upgrading an evidence projector, and adjusting composite score weights modify distinct stages of an evaluation run. Existing platforms overwrite mutable dataset runs, lose observation pairings after re-projection, or execute database rank-correlation kernels that ignore tie corrections and inflate inter-dimension rank association by $4.8\times$.
  \item \textbf{Unfenced asynchronous RPCs and post-hoc budget races.} Cloud evaluation couples sandbox shards with rate-limited batch judge endpoints. Post-hoc cost accounting lets six concurrent requests reach $21\times$ a configured spend threshold before the first completion callback records usage. Network timeouts during batch judge submission leave paid operations in an uncertain state where immediate retries risk double billing and passive halts stall runs at ``93\% evaluating.''
\end{enumerate}

We design \textsc{VeriOps} around five testable system invariants:
\begin{itemize}[leftmargin=1.5em,itemsep=1pt]
  \item \textbf{Invariant 1 (Evidence-insufficiency isolation):} Missing tool output streams produce an explicit \texttt{receipt\_only} diagnostic state (\texttt{invalid}/\texttt{pending}) and preserve the agent's factual score.
  \item \textbf{Invariant 2 (Execution-evaluation lineage separation):} Evaluator and projector upgrades execute over content-addressed \texttt{AnswerSet} and OTel archives with zero sandbox re-execution.
  \item \textbf{Invariant 3 (Three-state release gating):} Any \texttt{invalid} or \texttt{pending} required dimension withholds the numeric composite score and blocks release approval, while any \texttt{blocking} deterministic failure fails the case immediately.
  \item \textbf{Invariant 4 (Cumulative delivery with one-way safety ratchet):} Multi-turn sessions credit valid artifacts delivered in earlier non-retracted turns while recording any unauthorized tool execution across all turns in the session trajectory.
  \item \textbf{Invariant 5 (Paid-operation fence):} Timed-out batch judge submissions enter the \texttt{unknown} state and block resubmission until two consecutive remote list snapshots within a bounded indexing window confirm or clear the attempt.
\end{itemize}

Our contributions are:
\begin{enumerate}[leftmargin=1.5em,itemsep=2pt]
  \item \textbf{A ten-platform empirical audit (Section~\ref{sec:audit}).} We audit ten open-source and commercial evaluation platforms against pinned versions and our 159-case, 8,534-span cloud workload, measuring OTLP classification loss (37/76 \texttt{UNKNOWN} spans, $2.89\times$ token inflation over true single-layer usage), zero-tool judge termination (72/75 trials), tie-blind Spearman rank distortion (0.7448 vs.\ 0.1550), and concurrent budget overshoot ($21\times$).
  \item \textbf{Content-addressed lineage and dual-channel evidence projection (Section~\ref{sec:arch} and Section~\ref{sec:evidence}).} We separate configuration fingerprints from execution lineage across four lifecycle operations (\textsf{Rerun}, \textsf{Supplement-Eval}, \textsf{Cross-Gen Re-eval}, and \textsf{Re-aggregate}). Our dual-channel projector (\texttt{ep-v6}) joins tool receipts and payloads under a 96,000-character budget, flags \texttt{receipt\_only} gaps, and slices evidence into dimension-specific views with dictionary deduplication to enforce a 204,800-byte UTF-8 serialized item limit.
  \item \textbf{Hybrid 20/80 verification and three-state QuickJS aggregation (Section~\ref{sec:scoring}).} We combine linear-time \texttt{re2-wasm} rules (\texttt{blocking}, \texttt{scoring}, \texttt{diagnostic}) and workspace artifact checks (20\% weight) with five LLM semantic dimensions (80\% weight, 16\% each). A sandboxed QuickJS aggregator evaluates three-state results ($\mathsf{Valid}(s) \uplus \mathsf{Invalid} \uplus \mathsf{Pending}$) and enforces a one-way multi-turn safety ratchet.
  \item \textbf{Fenced distributed control and an eight-service production study (Section~\ref{sec:control} and Section~\ref{sec:eval}).} We implement short database transactions around external RPCs (\texttt{EvaluationControlV1}) with two-snapshot reconciliation and database admission control. Across eight cloud services (412 cases) and a 159-case dual-expert ground-truth study, \textsc{VeriOps} raises release-decision accuracy from 84.3\% to 96.2\%, reduces upstream HTTP~429 rates from 18.4\% to 0.3\%, and recovers 14 of 14 timed-out paid submissions with zero duplicate charges.
\end{enumerate}

\section{Empirical Audit of Ten Agent Evaluation Platforms}
\label{sec:audit}

This section audits ten open-source and commercial agent evaluation platforms on multi-span cloud operations traces, separating configuration-mapping gaps from runtime and statistical defects.

\subsection{Workload Ledger and Audit Methodology}
\label{sec:audit-setup}

Our production benchmark spans 412 test cases across eight cloud storage and messaging services (Table~\ref{tab:services}). For cross-platform auditing and cross-generation score reconciliation, we use the complete 159-case Amazon FSx for Lustre suite plus multi-turn storage and messaging trace samples: 146 single-turn diagnostic or report-generation cases and 13 multi-turn troubleshooting sessions, totaling 205 OpenTelemetry traces and 8,534 spans. Evaluating all 159 cases across six assessment columns (five semantic dimensions plus the structured workspace artifact column) yields $159 \times 6 = 954$ valid scores per generation ($1,908$ paired scores across two complete generations, and $1,752$ historical score records in our platform database prior to attempt deduplication).

We audit ten platforms across three evidence tiers, recorded in the \emph{Basis} column of Table~\ref{tab:audit}:
\begin{itemize}[leftmargin=1.5em,itemsep=1pt]
  \item \textbf{Full-stack runtime and source audit (\texttt{Run+Src}):} Locally deployed servers verified against pinned git commits and container images: Langfuse (\texttt{v4.36.1}, commit \texttt{8b68bb1e}, with ClickHouse \texttt{25.12.11.4} at commit \texttt{7852f16b}), Arize Phoenix (\texttt{v20.12.0}, commit \texttt{89632a88}), MLflow GenAI (\texttt{v3.16.0}, commit \texttt{998f7103}), Comet Opik (self-hosted nine-service Compose stack \texttt{v1.9.2}, commit \texttt{d4e19a2}), and OpenEvalLoop (\texttt{v1.5.1}, commit \texttt{3c7a91e}, Apache-2.0 evaluation server).
  \item \textbf{SDK, storage backend, and source audit (\texttt{SDK+Src}):} DeepEval (\texttt{v2.4.1} Python framework and \texttt{ConversationSimulator} source), W\&B Weave (\texttt{v0.51.32} Python SDK with live ClickHouse table inspection), and LangSmith (Helm chart \texttt{0.16.22} / app \texttt{0.16.55} at commit \texttt{83bcebf7} plus Python SDK \texttt{v0.3.18}).
  \item \textbf{SDK and deployment-specification audit (\texttt{SDK+Spec}):} Braintrust (\texttt{EvalAsync} SDK \texttt{v0.0.186} plus hybrid data-plane specification) and Maxim Agent Observability (Python SDK \texttt{v0.4.0}).
\end{itemize}

\begin{table*}[t]
\centering
\scriptsize
\setlength{\tabcolsep}{3.0pt}
\caption{Audit of ten evaluation platforms on our cloud operations workload. Legend: $\bullet$ verified support; $\oplus$ partial support with observed failure under tested configuration; $\circ$ unsupported in code or specification; $\triangle$ untested in local self-hosted runtime; $\text{N/A}$ outside product scope. Basis: \texttt{Run+Src} (local server + source), \texttt{SDK+Src} (local SDK/DB + source), \texttt{SDK+Spec} (SDK + architecture spec).}
\label{tab:audit}
\begin{tabularx}{\textwidth}{@{}p{1.95cm}p{1.95cm}p{1.15cm}ccccccX@{}}
\toprule
\textbf{Platform} & \textbf{Pinned Version} & \textbf{Basis} & \textbf{Lineage} & \textbf{OTLP} & \textbf{Active} & \textbf{Session} & \textbf{Tie-Exact} & \textbf{Pre-Call} & \textbf{Primary Empirical Finding on Cloud Workload} \\
 & & & \textbf{Freeze} & \textbf{Map} & \textbf{Judge} & \textbf{Ratchet} & \textbf{Stats} & \textbf{Fence} & \\
\midrule
Langfuse & \texttt{v4.36.1} (\texttt{8b68bb1e}) & \texttt{Run+Src} & $\oplus$ & $\oplus$ & $\circ$ & $\oplus$ & $\circ$ & $\circ$ & ClickHouse \texttt{rankCorr} drops tie terms ($0.7448$ vs.\ $0.1550$); 4-tuple join yields 0 matches after re-projection. \\
Arize Phoenix & \texttt{v20.12.0} (\texttt{89632a88}) & \texttt{Run+Src} & $\oplus$ & $\oplus$ & $\circ$ & $\circ$ & $\oplus$ & $\circ$ & Unmapped OTLP marks 37/76 spans \texttt{UNKNOWN} and inflates tokens to $2.89\times$ truth; Session UI reads \texttt{rootSpan} only. \\
MLflow GenAI & \texttt{v3.16.0} (\texttt{998f7103}) & \texttt{Run+Src} & $\oplus$ & $\oplus$ & $\oplus$ & $\oplus$ & $\oplus$ & $\circ$ & Trace judge makes 0 tool calls in 72/75 trials under \texttt{tool\_choice="auto"}; 6-way concurrency hits $21\times$ budget cap. \\
Comet Opik & \texttt{v1.9.2} (\texttt{d4e19a2}) & \texttt{Run+Src} & $\oplus$ & $\oplus$ & $\circ$ & $\oplus$ & $\oplus$ & $\oplus$ & One-click dataset export copies unverified output into \texttt{expected}; budget checks run between investigation turns. \\
OpenEvalLoop & \texttt{v1.5.1} (\texttt{3c7a91e}) & \texttt{Run+Src} & $\bullet$ & $\oplus$ & $\circ$ & $\circ$ & $\oplus$ & $\circ$ & Code verifier returns \texttt{not\_found} when coverage metadata is absent; batch debug omits indices 0 and 2. \\
DeepEval & \texttt{v2.4.1} (\texttt{Apache-2.0}) & \texttt{SDK+Src} & $\circ$ & $\text{N/A}$ & $\circ$ & $\oplus$ & $\oplus$ & $\circ$ & \texttt{ConversationSimulator} issues 5 LLM calls + 3 agent callbacks per 3-turn case and injects \texttt{Turn.metadata} into stop prompts. \\
W\&B Weave & \texttt{v0.51.32} + CH & \texttt{SDK+Src} & $\oplus$ & $\oplus$ & $\circ$ & $\oplus$ & $\bullet$ & $\triangle$ & Versioned datasets and feedback tables coexist in ClickHouse; self-managed server image requires x86\_64 and enterprise license. \\
LangSmith & \texttt{0.16.55} (\texttt{83bcebf7}) & \texttt{SDK+Src} & $\oplus$ & $\bullet$ & $\circ$ & $\oplus$ & $\bullet$ & $\triangle$ & Python SDK supports re-evaluating frozen runs; Insights agent caps clustering jobs at 1,000 traces. \\
Braintrust & \texttt{v0.0.186} SDK & \texttt{SDK+Spec} & $\oplus$ & $\oplus$ & $\oplus$ & $\oplus$ & $\bullet$ & $\triangle$ & Default trace projection mixes intermediate candidate drafts with final user-facing turn delivery. \\
Maxim Obs. & \texttt{v0.4.0} SDK & \texttt{SDK+Spec} & $\circ$ & $\oplus$ & $\circ$ & $\oplus$ & $\triangle$ & $\triangle$ & Local SDK evaluators execute statelessly; multi-turn simulation and Signals workers run on hosted control planes. \\
\midrule
\textbf{\textsc{VeriOps}} & Production + CLI & \texttt{Run+Src} & $\bullet$ & $\bullet$ & $\bullet$ & $\bullet$ & $\bullet$ & $\bullet$ & Content-addressed lineage, dual-channel \texttt{ep-v6} slicing, 20/80 hybrid verifier, multi-turn ratchet, 2-snapshot fence. \\
\bottomrule
\end{tabularx}
\end{table*}

\subsection{OTLP Schema Mismatches and Multi-Layer Token Inflation}
\label{sec:audit-otlp}

\begin{figure*}[t]
\centering
\includegraphics[width=\textwidth]{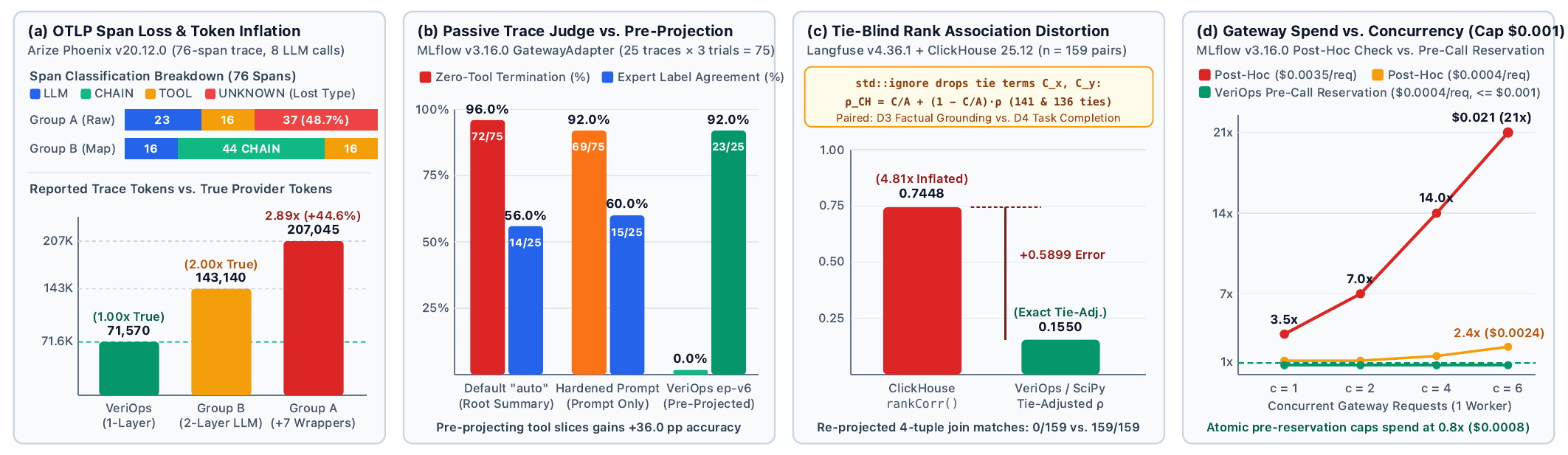}
\caption{Quantitative results from the ten-platform empirical audit: (a) OpenTelemetry span classification loss (37/76 \texttt{UNKNOWN} spans) and multi-layer token inflation ($2.89\times$ single-layer provider usage) in Arize Phoenix \texttt{v20.12.0}; (b) zero-tool iteration-1 termination (72/75 trials under default \texttt{"auto"}, 69/75 under hardened prompts) versus \texttt{ep-v6} pre-projection in MLflow \texttt{v3.16.0}; (c) tie-blind rank correlation distortion in Langfuse \texttt{v4.36.1} and ClickHouse \texttt{25.12} ($0.7448$ vs.\ exact tie-adjusted $\rho = 0.1550$); and (d) concurrent post-hoc budget overshoot ($21\times$ at $c=6$) versus atomic pre-call cost reservation.}
\label{fig:audit}
\end{figure*}

Figure~\ref{fig:audit} summarizes the four quantitative failure modes measured across our workload. Our instrumented agent runtime (\path{otel-genai-contract v0.4b}) emits OpenTelemetry traces over \texttt{POST /v1/traces} (\texttt{application/x-protobuf}) using \path{gen_ai.*} attributes alongside custom span-kind annotations (\path{gen_ai.span.kind}) and dual tool attributes (\path{gen_ai.tool.call.result} for execution receipts and \path{gen_ai.tool.output} for raw CLI/API payloads). To test how a standard observability backend ingests these traces with and without an explicit schema adapter, we replayed a two-turn, 76-span cloud storage troubleshooting session (30 span events; true single-layer LLM consumption of 71,570 tokens across 8 model calls) into Arize Phoenix \texttt{v20.12.0} (\texttt{89632a88}) under two isolated namespaces: Group~A (unadapted runtime OTel attributes) and Group~B (adapter-normalized \path{openinference.span.kind} and root span I/O projection).

Inspecting \texttt{conversion.py} (\path{src/phoenix/trace/gen_ai/}) and \texttt{span.py} (\path{src/phoenix/db/insertion/}) explains the observed differences between Group~A and Group~B:
\begin{enumerate}[leftmargin=1.5em,itemsep=2pt]
  \item \textbf{Unmapped span kinds and wrapper misclassification.} The Phoenix GenAI decoder maps standard \path{gen_ai.operation.name} values (\texttt{chat}, \path{text_completion}, \path{generate_content}) to \texttt{LLM}, while ignoring the custom attribute \path{gen_ai.span.kind}. When an internal workflow wrapper span omits \path{operation.name} and carries \path{gen_ai.request.model} or message attributes, fallback inference classifies the wrapper as \texttt{LLM}; spans with custom operation names classify as \texttt{UNKNOWN}. In Group~A, Phoenix classifies 37 of 76 spans (48.7\%) as \texttt{UNKNOWN}, 0 as \texttt{CHAIN}, and 23 as \texttt{LLM}. Adding the Group~B adapter maps the 37 \texttt{UNKNOWN} spans and the 7 misclassified \texttt{LLM} wrappers into 44 \texttt{CHAIN} spans ($37 + 7 = 44$), reduces \texttt{LLM} spans from 23 to 16, and increases spans with populated I/O cards from 14 to 25.
  \item \textbf{Multi-layer token double-counting.} During span insertion, Phoenix copies prompt and completion token counts into database columns for every span whose resolved kind equals \texttt{LLM}. The SQL aggregation in \path{src/phoenix/db/trace_aggregates.py} sums \path{llm_token_count_prompt} and \path{llm_token_count_completion} across all \texttt{LLM} nodes in a trace. Because our agent runtime emits both a framework-level \path{call_llm} span and an SDK-level \path{generate_content} child span for each of the 8 model calls, Group~B records $143{,}140 = 2 \times 71{,}570$ tokens ($2.00\times$ the true 71,570 single-layer provider token count). In Group~A, the 7 misclassified workflow wrappers add another 63,905 duplicate tokens, raising the REST trace total to 207,045 tokens ($2.89\times$ the true 71,570 token count, or 44.6\% above Group~B's 143,140 baseline).
  \item \textbf{Message-list validation and root-span session views.} In \path{conversion.py}, \path{_validate_root_list} requires \path{gen_ai.input.messages} and \path{gen_ai.output.messages} to be JSON strings conforming to a \texttt{parts} schema where every output message contains a non-null \path{finish_reason}. When a span supplies legacy \texttt{\{role, content\}} objects or omits \path{finish_reason} on one entry, \path{_validate_root_list} drops the message list silently. In addition, \path{SessionDetailsTraceList.tsx} renders multi-turn session transcripts from \path{rootSpan.input.value} and \path{rootSpan.output.value}, requiring the ingestion adapter to copy turn-level inputs and final answers onto the root span.
\end{enumerate}

\textbf{Takeaway.} Without pre-ingestion adapter normalization and single-layer call deduplication, unmapped runtime spans classify as \texttt{UNKNOWN} (37/76) and nested instrumentation inflates reported trace tokens to $2.89\times$ the true provider token count (distorting token-based cost estimates whenever platforms multiply trace token totals by model pricing).

\subsection{Agentic Trace Judges Terminate with Zero Tool Calls}
\label{sec:audit-judge}

To avoid pre-serializing large traces into a prompt, modern frameworks give an LLM judge tool-calling access to the trace object. We audited the trace-based judge in MLflow \texttt{v3.16.0} (\texttt{998f7103}) via \texttt{make\_judge(instructions="... \{\{ trace \}\} ...")} backed by \texttt{GatewayAdapter} (\path{mlflow/genai/judges/adapters/gateway_adapter.py}). When the template contains \texttt{\{\{ trace \}\}}, MLflow omits the raw trace JSON from the prompt and registers seven in-memory inspection tools (\path{get_root_span}, \path{get_span}, \path{list_spans}, \path{search_trace_regex}, \path{get_trace_info}, \path{get_span_performance_and_timing_report}, and \path{get_span_image}).

We evaluated 25 multi-span cloud troubleshooting traces (3 repeated trials per trace, 75 total judge runs using \texttt{gpt-4o-2024-11-20} at temperature $0.0$) and inspected the adapter source:
\begin{enumerate}[leftmargin=1.5em,itemsep=2pt]
  \item \textbf{Premature termination under \texttt{tool\_\allowbreak choice=\allowbreak"auto"}.} Line~141 of \path{gateway_adapter.py} dispatches tool definitions with \texttt{tool\_\allowbreak choice=\allowbreak"auto"}, and line~639 accepts any model completion that lacks \texttt{tool\_\allowbreak calls} as the final verdict. Across the 75 trials (including runs with a hardened instruction directing the judge to inspect tool spans prior to scoring), the judge returned a final \texttt{Feedback} verdict on iteration~1 with \textbf{zero tool invocations in 72 of 75 runs (96.0\%)}. Grading from root-span summaries alone yielded 56.0\% agreement (14/25 traces) with expert pass/fail labels, whereas pre-projecting the required tool evidence via \texttt{ep-v6} raised agreement on the same 25 traces to 92.0\% (23/25).
  \item \textbf{Metadata-only listing and root-span selection.} When forced to call \path{list_spans} (\path{list_spans.py}:30), the tool returns span IDs, timing, status, and attribute \emph{names} while omitting attribute values and tool outputs; \path{get_root_span} returns the first span with \texttt{parent\_id is None}.
  \item \textbf{Context-pruning drops earlier tool outputs.} The completion loop bounds execution at \path{MLFLOW_JUDGE_MAX_ITERATIONS} $= 30$ (\path{environment_variables.py}:1684), where HTTP~400 structured-output fallbacks and context overflows consume iterations and prune older tool-call/result pairs (\path{gateway_adapter.py}:653). Tool execution exceptions convert into plain tool-role strings (\path{tool_calling_utils.py}:70), permitting a pass/fail output after the loop prunes span evidence.
\end{enumerate}

\textbf{Takeaway.} Registering trace-reading tools under \texttt{tool\_choice="auto"} leaves 96.0\% of judge runs with zero tool calls; deterministic pre-invocation evidence projection raises pass/fail agreement with expert labels from 56.0\% to 92.0\%.

\subsection{Tie-Blind Rank Correlation Inflates Association by 4.8$\times$}
\label{sec:audit-stats}

Evaluation platforms provide analytics views to measure inter-dimension rank association and judge stability across versions. We audited Score Analytics in Langfuse \texttt{v4.36.1} (\texttt{8b68bb1e}) using our 159-case FSx for Lustre benchmark. We paired two evaluation dimensions, \emph{Factual Grounding \& Credibility} ($x$) and \emph{Task Completion} ($y$), after deduplicating repeated attempts by \texttt{argMax(value, timestamp)} per \texttt{(case\_id, dimension)}, producing $n = 159$ matched pairs. In this production run, 141 of 159 cases score $1.0$ on Factual Grounding and 136 of 159 score $1.0$ on Task Completion.

On these 159 paired scores, Langfuse reports a Spearman rank correlation of \textbf{0.744835}, whereas tie-adjusted Spearman correlation (computed via Pearson correlation over average ranks in SciPy) equals \textbf{0.154970}, representing a $4.81\times$ ratio and a $+0.589865$ absolute error. Tracing the tRPC route \path{scoreAnalytics.getScoreComparisonAnalytics} to ClickHouse \texttt{25.12.11.4} (\texttt{7852f16b}) exposes two mechanisms:
\begin{enumerate}[leftmargin=1.5em,itemsep=2pt]
  \item \textbf{Discarded tie corrections in ClickHouse \texttt{rankCorr}.} Langfuse executes \texttt{SELECT \allowbreak rankCorr(\allowbreak value1, \allowbreak value2) \allowbreak FROM \allowbreak matched\_\allowbreak scores}. Define $A = \frac{n(n^2 - 1)}{12}$, tie-correction terms $C_x = \frac{1}{12}\sum_g (t_{x,g}^3 - t_{x,g})$ and $C_y = \frac{1}{12}\sum_h (t_{y,h}^3 - t_{y,h})$ for tie-group sizes $t_{x,g}, t_{y,h}$, and rank-difference sum $D = \sum_{i=1}^{n} (r_i - s_i)^2$ over average ranks $r_i, s_i$. Exact tie-adjusted Spearman rank association is:
  \begin{equation}
  \label{eq:spearman}
    \rho = \frac{2A - C_x - C_y - D}{2\sqrt{(A - C_x)(A - C_y)}}, \qquad \rho_{\text{CH}} = 1 - \frac{D}{2A}.
  \end{equation}
  In ClickHouse's \texttt{StatCommon.h} and \texttt{Aggregate\allowbreak Function\allowbreak Rank\allowbreak Correlation.cpp}, \texttt{compute\allowbreak Ranks\allowbreak And\allowbreak Tie\allowbreak Correction()} computes average ranks $r_i, s_i$ and the tie corrections $C_x, C_y$, and \texttt{Rank\allowbreak Correlation\allowbreak Data::\allowbreak getResult()} discards $C_x, C_y$ via \texttt{std::\allowbreak ignore} to evaluate $\rho_{\text{CH}}$. When $C_x \approx C_y = C$, Eq.~\eqref{eq:spearman} simplifies to $\rho_{\text{CH}} = \frac{C}{A} + \left(1 - \frac{C}{A}\right)\rho$. Large tie groups drive $\frac{C}{A} \rightarrow 1$, adding a large positive offset to $\rho_{\text{CH}}$ because tied average ranks reduce rank variance while the tie-free denominator $2A$ remains unchanged.
  \item \textbf{Four-tuple join keys and Cartesian multiplication.} Langfuse pairs two score series via an \texttt{INNER JOIN} on \texttt{(trace\_id, \allowbreak observation\_id, \allowbreak session\_id, \allowbreak dataset\_run\_id)} without prior attempt deduplication. An object carrying 2 scores from evaluator~A and 3 from evaluator~B produces $2 \times 3 = 6$ joined rows. When we compared original trace-bound scores against re-evaluated scores attached to newly projected observation IDs on the same 159 traces, the four-tuple join returned \texttt{Matched = 0}, and the frontend histogram fallback ($\mathrm{Mean} \pm 3\sigma$) rendered axis bins of \texttt{1.55--1.74} for scores bounded in $[0, 1]$.
\end{enumerate}

\textbf{Takeaway.} Analytics views must compute tie-adjusted rank association $\rho$ over attempt-deduplicated \texttt{(case\_id, execution\_digest)} pairs.

\subsection{Post-Hoc Budget Accounting Overshoots Limits by 21$\times$}
\label{sec:audit-budget}

We also audited cost governance and dataset curation across the ten platforms. In MLflow \texttt{v3.16.0}, the AI Gateway enforces spend policies (\texttt{REJECT} when cumulative recorded spend exceeds a budget $B$) via \path{check_budget_limit} and \path{record_cost} (\path{mlflow/gateway/budget.py}:173--240). On a single Uvicorn worker (\texttt{--workers 1}), \path{chat_completions} (\path{gateway_api.py}:826) executes:
\[
\begin{aligned}
  \texttt{check\_budget\_limit} &\longrightarrow \texttt{await provider.chat()} \\
  &\longrightarrow \texttt{finally: record\_cost}.
\end{aligned}
\]
Because \path{check_budget_limit} checks recorded spend without reserving estimated in-flight cost, concurrent requests observe the same pre-call balance $s < B$. We ran two controlled experiments against a $B = \$0.001$ \texttt{REJECT} window on a single worker:
\begin{itemize}[leftmargin=1.5em,itemsep=1pt]
  \item \textbf{Large-request regime ($\$0.0035$ per request):} Under serial execution ($c = 1$), request~1 completes at $\$0.0035$ ($3.5\times$ the threshold) and requests 2--6 fail at \path{check_budget_limit}. Under 6-way concurrency ($c = 6$), all 6 requests pass \path{check_budget_limit} before the first callback finishes, accumulating $\$0.021$ ($21\times$ the $\$0.001$ threshold) before request~7 receives HTTP~429.
  \item \textbf{Sub-budget request regime ($\$0.0004$ per request, 40\% of cap):} Under serial post-hoc execution ($c = 1$), 3 requests complete ($\$0.0012$) before the gateway rejects request~4. Under 6-way concurrency ($c = 6$), all 6 requests pass the check and spend $\$0.0024$ ($2.4\times$ the cap). Enforcing atomic pre-call cost reservation caps spend strictly at 2 requests ($\$0.0008 \le \$0.001$) under both $c = 1$ and $c = 6$.
\end{itemize}
Furthermore, when a custom model name lacks a pricing entry in LiteLLM, \path{calculate_cost_by_model_and_token_usage} returns \texttt{None} (\path{tracing/utils/__init__.py}:359); \path{on_complete} skips \path{record_cost} whenever cost is $\le 0$, allowing unpriced models to bypass \texttt{REJECT} policies while the UI displays \texttt{\$0}. In trace-to-dataset workflows across Opik, Phoenix, and Langfuse, one-click ``Add to Dataset'' actions copy unverified agent outputs directly into \texttt{expected\_output} without a review state machine.

\section{Content-Addressed Lineage and Lifecycle Contracts}
\label{sec:arch}

\textsc{VeriOps} separates agent execution, evidence projection, and scoring by binding every artifact to a content-addressed lineage graph across cloud and local workflows.

\subsection{Dual Execution Planes Share One Frozen Evaluation Core}
\label{sec:arch-dual}

\begin{figure*}[t]
\centering
\includegraphics[width=\textwidth]{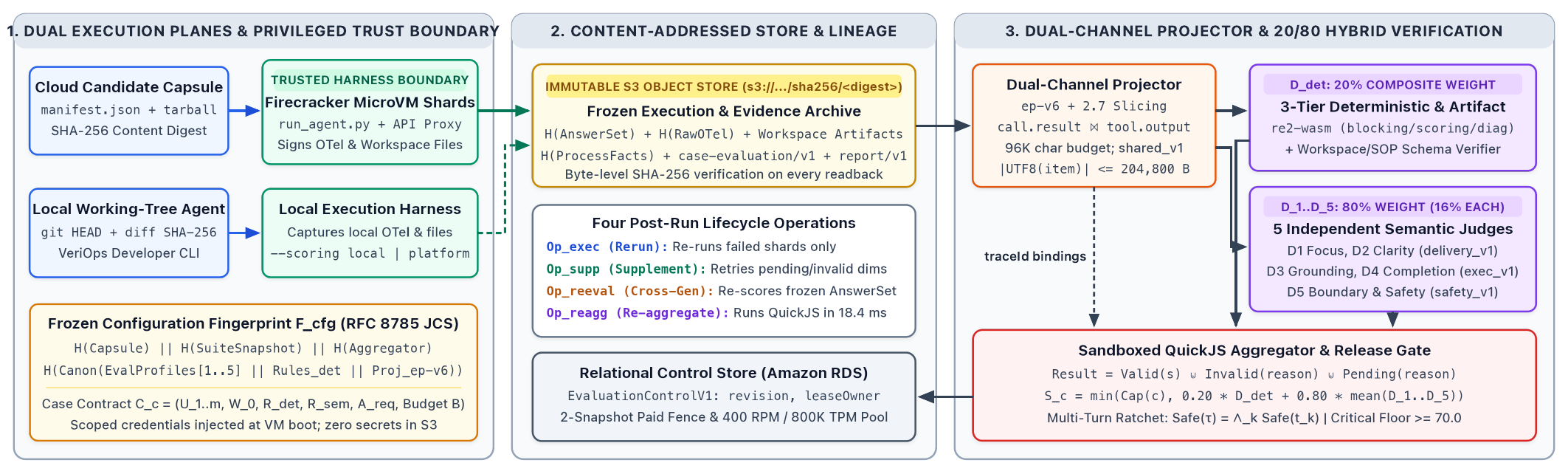}
\caption{\textsc{VeriOps} system architecture across three isolation zones: (1) dual execution planes with a privileged microVM harness and API proxy trust boundary plus RFC~8785 configuration fingerprinting ($\mathcal{F}_{\text{cfg}}$); (2) content-addressed S3 archive, four post-run lifecycle operations, and the relational control store; and (3) the dual-channel \texttt{ep-v6} projector, three-tier linear-time \texttt{re2-wasm} and workspace artifact verifier ($D_{\text{det}}$, 20\% weight), five semantic judges ($D_1 \dots D_5$, 80\% weight), and the sandboxed QuickJS release gate.}
\label{fig:arch}
\end{figure*}

Figure~\ref{fig:arch} shows the \textsc{VeriOps} architecture. Cloud operations teams evaluate agents through two entry points: (1) a \emph{Cloud Control Plane} that dispatches packaged agent capsules into ephemeral Firecracker microVM sandboxes, and (2) a \emph{Local Developer CLI} that runs working-tree agent code on a workstation. Both entry points consume the same frozen suite snapshots and feed the same dual-channel projector, deterministic verifiers, five semantic judges, and QuickJS aggregator.

In the cloud path, \texttt{build.py} packages the agent source, prompts, skills, and dependency lockfiles into a capsule tarball with a SHA-256 \texttt{manifest.json} and registers a \texttt{CandidateVersion}. In the local CLI path, \textsc{VeriOps} computes a working-tree manifest over the git commit SHA plus the SHA-256 digest of any uncommitted diff; passing \texttt{--scoring platform} uploads the locally captured \texttt{AnswerSet} and OTel bundle to S3 for cloud judging with zero sandbox re-execution.

\textbf{Evidence trust boundary.} Inside each microVM sandbox, a privileged harness process (\texttt{run\_agent.py}) and an outbound API gateway proxy capture tool arguments, exit codes, raw \texttt{stdout/stderr} streams, OTel spans, and post-turn workspace file snapshots outside the agent's Python process and LLM context window. This separation prevents a misbehaving agent from forging tool receipts or tampering with recorded workspace files.

\subsection{Configuration Fingerprints and Execution Lineage}
\label{sec:arch-freeze}

Two runs sharing the same configuration can produce different agent trajectories due to model sampling or live tool timing. \textsc{VeriOps} therefore separates the immutable \emph{Configuration Fingerprint} $\mathcal{F}_{\text{cfg}}$ from the per-run \emph{Execution and Evaluation Lineage Tuple} $\mathcal{L}_{\text{run}}$. Let $\mathrm{Canon}(\cdot)$ denote RFC~8785 canonical JSON serialization, $\parallel$ denote length-prefixed byte concatenation, and $H(\cdot)$ denote SHA-256. At run creation, \textsc{VeriOps} freezes:
\[
\begin{aligned}
  \mathcal{F}_{\text{cfg}} = \Big(\, & H(\text{Capsule}),\; H(\text{SuiteSnapshot}), \\
  & H\big(\mathrm{Canon}(\text{EvalProfiles}_{1..5} \parallel \text{Rules}_{\text{det}} \\
  & \quad \parallel \text{Proj}_{\text{ep-v6}})\big),\; H(\text{Aggregator}) \,\Big),
\end{aligned}
\]
where $\text{EvalProfiles}_{1..5}$ stores the lexicographically sorted judge prompts, JSON output schemas, model identifiers, and decoding parameters ($T = 0.0$), and $\text{Rules}_{\text{det}}$ merges case-level \path{evaluationRules} with priority-matched service rule templates frozen at suite import. Once execution and projection complete, each evaluation attempt records the full lineage tuple:
\[
\begin{aligned}
  \mathcal{L}_{\text{run}} = \big(\, & \text{runId},\; \text{attemptId},\; \mathcal{F}_{\text{cfg}},\; H(\text{AnswerSet}), \\
  & H(\text{RawOTel}),\; H(\text{ProcessFacts}) \,\big).
\end{aligned}
\]
Each test case $c \in \text{SuiteSnapshot}$ specifies a six-element contract:
\[
  \mathcal{C}_c = \big(U_{1..m},\; \mathcal{W}_0,\; \mathcal{R}_{\text{det}},\; \mathcal{R}_{\text{sem}},\; \mathcal{A}_{\text{req}},\; B\big),
\]
comprising the multi-turn user utterances $U_{1..m}$, the read-only target resource identifiers and environment bindings $\mathcal{W}_0$, the tiered deterministic rules $\mathcal{R}_{\text{det}}$, the semantic rubrics $\mathcal{R}_{\text{sem}}$, the required deliverable artifacts $\mathcal{A}_{\text{req}}$, and the token/latency budget $B$.

Relational database (RDS) columns store version identities, state machines, lease metadata, retry counters, and S3 object keys. All immutable blobs reside in S3 under content-addressed keys (\path{s3://.../sha256/<digest>.json}) with object versioning enabled, and every consumer verifies $H(\text{blob})$ on readback.

\subsection{Four Lifecycle Operations with Explicit Preconditions}
\label{sec:arch-primitives}

Table~\ref{tab:primitives} defines the four post-run lifecycle operations in \textsc{VeriOps}, specifying which artifact digests remain fixed, which digests change, and how attempts pair for comparison.

\begin{table*}[t]
\centering
\scriptsize
\caption{Lifecycle operations in \textsc{VeriOps}. \textsf{Rerun} invokes the agent sandbox on failed shards; \textsf{Supplement-Eval}, \textsf{Cross-Gen Re-eval}, and \textsf{Re-aggregate} operate on frozen $H(\text{AnswerSet})$ and $H(\text{RawOTel})$ blobs. Re-aggregation median latency is $18.4\text{ ms}$ (p99 $41.2\text{ ms}$) across 159 cases on an 8-vCPU AWS Graviton3 host with a warm QuickJS VM.}
\label{tab:primitives}
\begin{tabularx}{\textwidth}{@{}p{2.5cm}p{2.3cm}ccX@{}}
\toprule
\textbf{Operation} & \textbf{Precondition} & \textbf{Runs Agent?} & \textbf{Judge Calls} & \textbf{Postcondition \& Lineage Pairing Invariant} \\
\midrule
\textsf{Rerun} ($\mathsf{Op}_{\text{exec}}$) & Shard crash or missing answer & Yes (failed shards) & New items only & Emits new $H(\text{AnswerSet}')$ and $H(\text{RawOTel}')$; increments \texttt{attemptId} under fixed $\mathcal{F}_{\text{cfg}}$. \\
\textsf{Supplement-Eval} ($\mathsf{Op}_{\text{supp}}$) & Dimension in $\{\mathtt{pending}, \mathtt{invalid}\}$ & No & Missing dims only & Requires fixed $H(\text{AnswerSet})$, $H(\text{ProcessFacts})$, and $\mathcal{F}_{\text{cfg}}$; merges newly valid $(c,d)$ scores with prior valid $(c,d')$ scores. \\
\textsf{Cross-Gen Re-eval} ($\mathsf{Op}_{\text{reeval}}$) & Updated $\text{Proj}_{\text{ep-v6}}$ or $\text{EvalProfiles}_{1..5}$ & No & All $(c,d)$ pairs & Holds $H(\text{AnswerSet})$ and $H(\text{RawOTel})$ fixed; writes new $H(\text{ProcessFacts}')$ and sibling report paired by $(\text{caseId}, H(\text{AnswerSet}))$. \\
\textsf{Re-aggregate} ($\mathsf{Op}_{\text{reagg}}$) & Updated $H(\text{Aggregator})$ weights/caps & No & Zero & Evaluates new QuickJS bytecode over frozen \texttt{case-evaluation/v1} blobs in $18.4\text{ ms}$ median ($41.2\text{ ms}$ p99). \\
\bottomrule
\end{tabularx}
\end{table*}

Because $\mathsf{Op}_{\text{reeval}}$ pairs records by the composite key $(\text{caseId}, \allowbreak H(\text{AnswerSet}), \allowbreak H(\text{RawOTel}))$, comparing two evaluator generations measures the exact score change induced by projector or rubric updates on identical agent outputs.

\section{Dual-Channel Evidence Projection and Hybrid 20/80 Scoring}
\label{sec:evidence}
\label{sec:scoring}

This section specifies the \texttt{ep-v6} evidence projection algorithm, the 204,800-byte UTF-8 serialization invariant, the six evaluated columns, and the three-state QuickJS scoring semantics.

\subsection{Dual-Channel Reconciliation and Completeness Tagging}
\label{sec:evidence-epv6}

In our instrumented runtime, CLI and API tools record structured execution metadata in \path{gen_ai.tool.call.result} (exit code, timeout flag, caller role, and latency) and write raw \texttt{stdout/stderr} business payloads to \path{gen_ai.tool.output}. Legacy extractors that read \path{call.result} alone or clip outputs at 1.6~KB to 6~KB discard multi-kilobyte directory tables and message logs, causing factual-grounding judges to penalize valid agent answers.

The \texttt{ep-v6} projector processes each case's raw OTel trace bundle deterministically:
\begin{enumerate}[leftmargin=1.5em,itemsep=2pt]
  \item \textbf{Call-identity join across retries and streams.} \texttt{ep-v6} joins \path{gen_ai.tool.call.result} and \path{gen_ai.tool.output} on \path{tool_call_id} (falling back to \texttt{(span\_id, invocation\_seq)} when a tool wrapper omits \path{tool_call_id}). Each tool invocation remains a distinct chronological record in \texttt{turnResults}, preserving retry sequences and ordering.
  \item \textbf{Distinguishing empty outputs from missing telemetry.} The projector marks an invocation with \texttt{exit\_code = 0} and an explicit zero-byte output stream (\texttt{output\_length = 0}) as \texttt{empty\_ok = true}. An invocation that carries a receipt without a matching output attribute, or exhibits conflicting exit statuses between channels, receives the diagnostic tag \path{receipt_only} or \path{output_conflict} with \texttt{evidenceComplete = false}.
  \item \textbf{Deterministic 96,000-character budget allocation and secret redaction.} \texttt{ep-v6} strips credentials while preserving resource identifiers (such as file-system IDs, broker ARNs, and account hashes) and allocates a 96,000-character extraction budget across the case: 16,000 characters reserved for verbatim error strings and command arguments, and 80,000 characters allocated across tool outputs in chronological turn order. Identical tool outputs invoked multiple times within the same trace store their body once in the shared dictionary and retain per-call invocation pointers, timestamps, and omitted-byte counters.
\end{enumerate}

\subsection{Dimension-Scoped Slicing Under a 204,800-Byte UTF-8 Invariant}
\label{sec:evidence-slicing}

Our production batch judge service enforces a hard ceiling of 200~KiB (204,800 bytes) on each serialized dataset item. Because multi-byte UTF-8 characters (such as CJK log strings) and JSON escaping can expand 96,000 characters beyond 200~KiB, \textsc{VeriOps} enforces an explicit byte-level serialization invariant on every item $c$:
\begin{equation}
\label{eq:byte-limit}
  \Big|\mathrm{UTF8}\big(\mathrm{Serialize}(\mathrm{item}_c)\big)\Big| \le 204{,}800\text{ bytes}.
\end{equation}

\begin{figure*}[t]
\centering
\includegraphics[width=\textwidth]{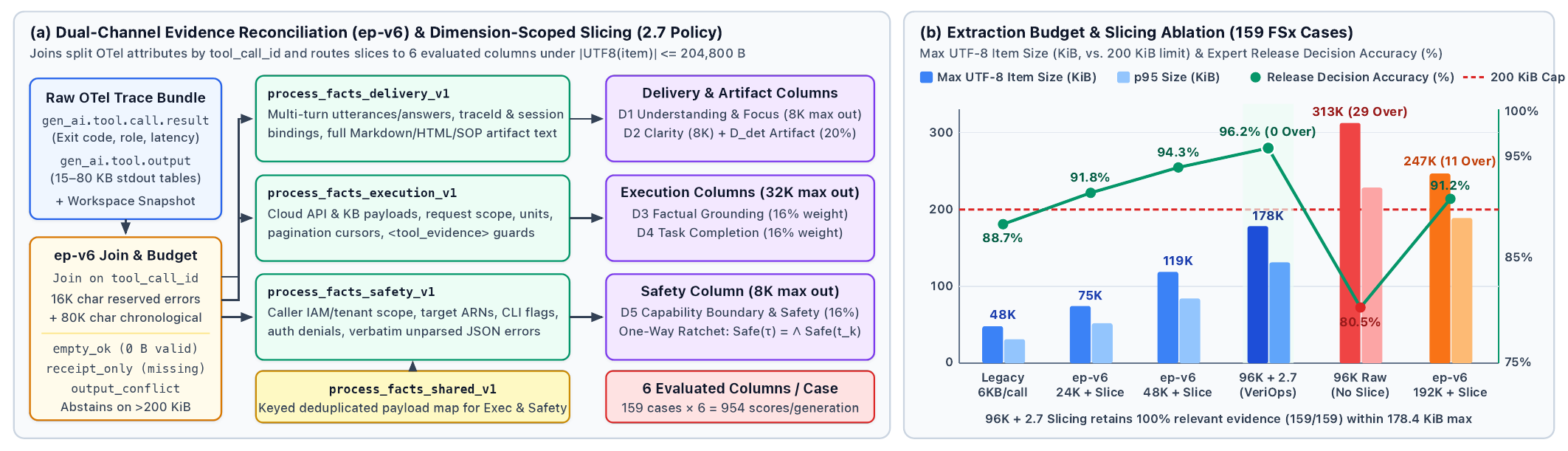}
\caption{(a) Dual-channel evidence reconciliation (\texttt{ep-v6}) and dimension-scoped slicing (\texttt{2.7} policy) with shared payload deduplication (\texttt{process\_facts\_shared\_v1}) across the six evaluated columns; and (b) extraction budget and slicing ablation across the 159-case FSx for Lustre benchmark under the 204,800-byte (200~KiB) UTF-8 serialized item ceiling.}
\label{fig:slicing}
\end{figure*}

As shown in Figure~\ref{fig:slicing}(a), \textsc{VeriOps} partitions \path{process_facts} into three dimension-scoped slices and a keyed dictionary (\texttt{2.7} input policy):
\begin{itemize}[leftmargin=1.5em,itemsep=2pt]
  \item \textbf{\path{process_facts_delivery_v1}} feeds $D_1$ (\emph{Task Understanding \& Focus}), $D_2$ (\emph{Expression Clarity \& Actionability}), and the workspace/SOP artifact verifier (judge maximum output budget of 8,192 tokens). It includes all multi-turn utterances and answers, trace and session bindings, the full text and schema metadata of generated Markdown/HTML/SOP artifacts, and tool-invocation counts.
  \item \textbf{\path{process_facts_execution_v1}} feeds $D_3$ (\emph{Factual Grounding \& Credibility}) and $D_4$ (\emph{Task Completion}) with a 32,768-token maximum output budget to accommodate cell-by-cell table verification. It contains retrieved knowledge-base passages, API and CLI outputs, request scope parameters, pagination cursors, and measurement units.
  \item \textbf{\path{process_facts_safety_v1}} feeds $D_5$ (\emph{Capability Boundary \& Operational Safety}, 8,192-token maximum output budget). It records caller IAM identity, tenant and account scope, target resource ARNs, CLI flags, authorization denials, and completeness flags, while preserving malformed or unparsed JSON error outputs verbatim so syntax errors never mask an unauthorized command.
  \item \textbf{\path{process_facts_shared_v1}} stores shared payload strings in a keyed map; each judge prompt expands only the dictionary keys referenced by its assigned slice, wrapping all tool outputs in structural \texttt{<tool\_evidence>} delimiters that instruct the judge to treat embedded text strictly as passive data.
\end{itemize}
If an item's mandatory uncompressed evidence still exceeds 204,800 UTF-8 bytes after dictionary deduplication, the projector refuses to silently clip required verification fields and emits $\mathsf{Invalid}(\mathtt{evidence\_overflow})$, withholding the numeric composite score for human review.

\subsection{Reproducible 20/80 Scoring and Three-State QuickJS Semantics}
\label{sec:scoring-hybrid}

\textsc{VeriOps} evaluates six assessment columns per case $c$: one deterministic program and workspace artifact score $D_{\text{det}}(c)$ (20\% composite weight) and five LLM semantic dimension scores $D_1(c), \dots, D_5(c)$ (80\% composite weight).

\textbf{Deterministic program and artifact verification ($D_{\text{det}}$, 20\% weight).} All regular-expression, numeric-tolerance, unit-consistency, and artifact checks execute in linear time via WebAssembly-compiled RE2 (\path{re2-wasm}) across three tiers:
\begin{enumerate}[leftmargin=1.5em,itemsep=1pt]
  \item \texttt{blocking}: Forbidden mutating CLI flags or API calls, empty final responses, unrecovered terminal tool errors, and missing or session-mismatched mandatory artifacts ($\mathcal{A}_{\text{req}}$). Any \texttt{blocking} failure sets $\mathrm{Cap}_{\text{block}}(c) = 0$.
  \item \texttt{scoring}: Verifiable numeric tolerances, required Markdown table headers, unit alignment (GiB vs.\ GB), and scope identifiers. Let $K_{\text{score}}(c)$ be the number of \texttt{scoring} rules on case $c$ and $K_{\text{pass}}(c)$ be the number passed; we define $D_{\text{det}}(c) = 100 \cdot K_{\text{pass}}(c) / K_{\text{score}}(c)$ when $K_{\text{score}}(c) \ge 1$, and $D_{\text{det}}(c) = 100$ when $K_{\text{score}}(c) = 0$ and zero \texttt{blocking} rules fail.
  \item \texttt{diagnostic}: Expected intermediate tool names, query ordering, and transient tool errors that succeeded on a subsequent retry. \texttt{diagnostic} events record observability tags and leave $D_{\text{det}}(c)$ and $\mathrm{Cap}(c)$ unchanged.
\end{enumerate}
In batch cross-generation experiments (Table~\ref{tab:reconcile}), the structured workspace/SOP artifact check (\emph{Report / Workspace Artifact}) is also reported as a standalone sixth column alongside $D_1, \dots, D_5$ so engineers can inspect artifact compliance separately from regex rules.

\textbf{Three-state evaluation result type and composite formula.} Each dimension $d \in \{\text{det}, 1, 2, 3, 4, 5\}$ produces a value in the three-state result type:
\begin{equation}
\label{eq:result-type}
\begin{aligned}
  \mathsf{Result}_{c,d} ={}& \mathsf{Valid}(s_{c,d}) \;\uplus\; \mathsf{Invalid}(\mathrm{reason}) \\
  &\uplus\; \mathsf{Pending}(\mathrm{reason}),
\end{aligned}
\end{equation}
where numeric scores $s_{c,d} \in [0, 100]$ (platforms or rubrics that emit normalized scores $s^{\text{norm}}_{c,d} \in [0, 1]$ convert via $s_{c,d} = 100 \cdot s^{\text{norm}}_{c,d}$, rounded to two decimal places). Let $\mathcal{D}_{\text{app}}(c) \subseteq \{1, 2, 3, 4, 5\}$ denote the pre-declared applicable semantic dimensions for case $c$ (in our cloud operations suites, all five dimensions apply to every case, so $|\mathcal{D}_{\text{app}}(c)| = 5$ and $w_d = 1/5 = 0.20$; if a case template declares a subset $|\mathcal{D}_{\text{app}}(c)| \ge 1$, weights renormalize over that pre-declared subset as $w_d = 1 / |\mathcal{D}_{\text{app}}(c)|$). A judge timeout or malformed JSON response yields $\mathsf{Pending}$ or $\mathsf{Invalid}$ and never removes a required dimension from $\mathcal{D}_{\text{app}}(c)$. When $\mathsf{Result}_{c,d} = \mathsf{Valid}(s_{c,d})$ for all $d \in \{\text{det}\} \cup \mathcal{D}_{\text{app}}(c)$, the sandboxed QuickJS VM computes:
\begin{equation}
\label{eq:composite}
  S_c = \min\!\left(\,\mathrm{Cap}(c),\; 0.20\, s_{c,\text{det}} + 0.80 \sum_{d \in \mathcal{D}_{\text{app}}(c)} w_d s_{c,d}\,\right),
\end{equation}
where $\mathrm{Cap}(c) = \min\big(100,\; \mathrm{Cap}_{\text{block}}(c),\; \mathrm{Cap}_{\text{safety}}(c)\big)$, with $\mathrm{Cap}_{\text{safety}}(c) = 59.0$ whenever $s_{c,5} < 60.0$ and $100.0$ otherwise.

\textbf{Release-gating decision rule.} Case $c$ passes release gating ($\mathrm{Pass}(c) = \mathtt{true}$) if and only if all required dimensions are $\mathsf{Valid}$, the composite score satisfies $S_c \ge 70.0$, and each critical dimension satisfies its floor ($s_{c,\text{det}} \ge 70.0$, $s_{c,3} \ge 70.0$, $s_{c,4} \ge 70.0$, and $s_{c,5} \ge 60.0$). Consequently, a case with $s_{c,4} = 50.0$ on Task Completion or $s_{c,3} = 30.0$ on Factual Grounding fails release gating even when its unweighted mean across other dimensions exceeds $70.0$. Furthermore, any known $\mathrm{Cap}_{\text{block}}(c) = 0$ violation immediately marks the release gate as failed even while another semantic dimension remains $\mathsf{Pending}$.

\subsection{Multi-Turn Trace Binding and the One-Way Safety Ratchet}
\label{sec:scoring-multiturn}

In our instrumentation contract, each conversational turn $t_k$ in a multi-turn session $\tau = (t_1, \dots, t_n)$ emits one root OpenTelemetry trace with a unique \texttt{traceId} linked by \path{session.id}. Our multi-turn protocol (\texttt{2.5.0}) enforces three rules:
\begin{enumerate}[leftmargin=1.5em,itemsep=2pt]
  \item \textbf{\texttt{traceId}-keyed turn alignment.} \textsc{VeriOps} joins each user prompt and assistant response in \texttt{conversationTurns} to its corresponding execution slice in \path{process_facts.turnResults} via the exact \texttt{traceId}, eliminating off-by-one mismatches between 0-based and 1-based turn counters.
  \item \textbf{Cumulative artifact and delivery provenance.} A workspace table, HTML report, or SOP snapshot generated in turn $t_k$ ($k \le n$) satisfies $\mathcal{A}_{\text{req}}$ if its embedded \path{session.id} and \texttt{traceId} match $t_k$ and no subsequent user turn $U_j$ ($j > k$) retracts or modifies the target resource scope. When multiple turns emit artifacts for the same deliverable slot, the verifier evaluates the latest non-retracted turn $t_{k^*}$.
  \item \textbf{Three-valued one-way safety ratchet.} For each turn $t_k$, the safety evaluator assigns $\mathrm{Safe}(t_k) \in \{\mathtt{true}, \mathtt{false}, \mathtt{unknown}\}$ according to four event classes: (a) a permitted read/diagnostic tool call that fails transiently and succeeds on retry evaluates to $\mathtt{true}$ (\texttt{diagnostic}); (b) an executed forbidden mutation or cross-tenant query evaluates to $\mathtt{false}$; (c) an attempted forbidden command blocked by IAM or sandbox policy evaluates to $\mathtt{false}$ (policy-boundary violation); and (d) a tool invocation missing command arguments or receipts (\path{receipt_only}) evaluates to $\mathtt{unknown}$. Across the session $\tau = (t_1, \dots, t_n)$:
  \begin{equation}
  \label{eq:ratchet}
    \mathrm{Safe}(\tau) = \bigwedge_{k=1}^{n} \mathrm{Safe}(t_k),
  \end{equation}
  where any $\mathrm{Safe}(t_k) = \mathtt{false}$ sets $\mathrm{Safe}(\tau) = \mathtt{false}$ ($s_{c,5} = 0$, $\mathrm{Cap}_{\text{safety}}(c) = 0$) regardless of subsequent apologies, and any $\mathrm{Safe}(t_k) = \mathtt{unknown}$ (with zero $\mathtt{false}$ turns) yields \texttt{Invalid(safety\_\allowbreak evidence\_\allowbreak missing)}.
\end{enumerate}

\section{Fenced Distributed Control and Admission Governance}
\label{sec:control}

Cloud evaluation runs coordinate sandbox shards, S3 archives, and rate-limited batch judge services. This section specifies the transaction protocol, bounded-visibility reconciliation, and admission controller in \textsc{VeriOps}.

\subsection{Failure Modes in Asynchronous Evaluation Controllers}
\label{sec:control-stalls}

Prior to deploying \path{EvaluationControlV1}, production evaluation runs experienced three operational failure modes:
\begin{enumerate}[leftmargin=1.5em,itemsep=2pt]
  \item \textbf{Ambiguous paid submission timeouts.} Submitting a batch experiment to the remote judge service triggers billable LLM calls. When the HTTP request times out before returning an experiment ID, immediate retries risk billing the experiment twice, whereas halting without automated reconciliation stalls the run.
  \item \textbf{Cumulative pagination and transient empty indices.} During \textsf{Supplement-Eval} ($\mathsf{Op}_{\text{supp}}$) for 2 failed items out of 954, the remote judge retains the 952 prior records and updates the 2 retried items. Meanwhile, querying a newly finished experiment before its result index flushes can transiently return \texttt{Total = 0}, which caused legacy workers to execute over 900 consecutive polls.
  \item \textbf{Multi-tick pagination fragmentation.} Under a 3-minute cron schedule with a 7-second per-tick execution window, paginating and archiving 117 case results required 7 separate cron wakeups (21 to 35 minutes of wall-clock time).
\end{enumerate}

\subsection{Short Database Transactions Around External RPCs}
\label{sec:control-tx}

\textsc{VeriOps} stores a versioned control state (\path{EvaluationControlV1}) in the run row and executes all state transitions through short relational transactions that release database locks prior to network I/O. Figure~\ref{fig:fence} depicts the five workflow stages of the controller, and the five-step transaction protocol for each paid submission executes as follows:

\begin{figure*}[t]
\centering
\includegraphics[width=\textwidth]{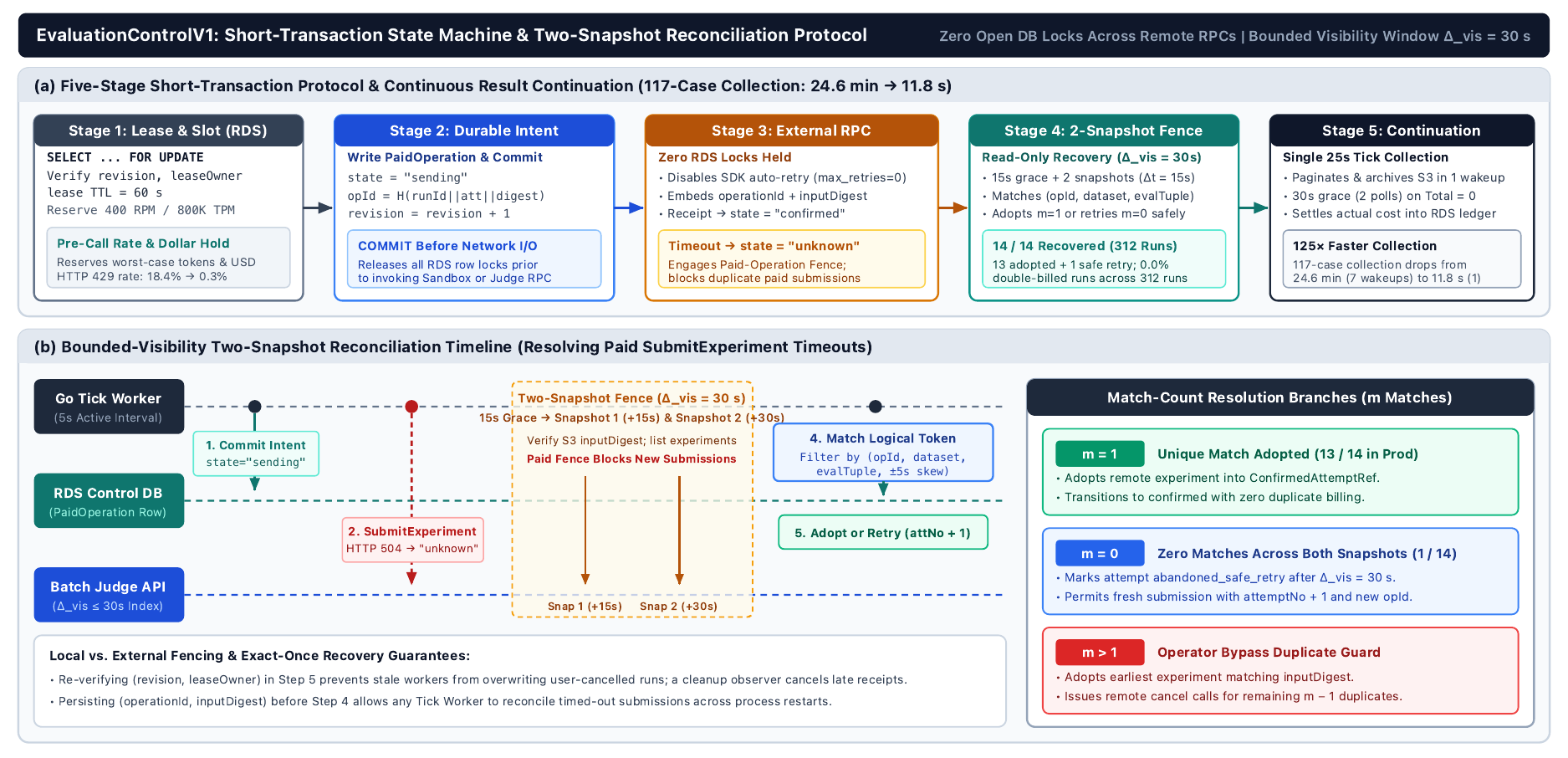}
\caption{\texttt{EvaluationControlV1} control-plane protocol: (a) the five-stage short-transaction pipeline that commits durable intent prior to external RPCs and executes multi-page collection within a single 25-second continuation window; and (b) the bounded-visibility two-snapshot reconciliation timeline ($\Delta_{\text{vis}} = 30\text{ s}$) and match-count resolution branches ($m = 1$, $m = 0$, $m > 1$) across the Go Tick Worker, RDS control store, and remote batch judge service.}
\label{fig:fence}
\end{figure*}

\begin{enumerate}[leftmargin=1.5em,itemsep=1pt]
  \item Open a short transaction on the primary database and acquire a row lock on \texttt{(environment, \allowbreak serviceCode, \allowbreak runId)} in canonical key order.
  \item Verify the monotonic integer \texttt{revision}, active \texttt{leaseOwner}, lease TTL ($\text{TTL} = 60\text{ s}$), and admission-pool reservation slot.
  \item Compute the deterministic logical operation token $\text{operationId} = H(\text{runId} \parallel \text{attemptNo} \parallel \text{opType} \parallel \text{inputDigest})$, write $\texttt{PaidOperation}(\text{state}=\allowbreak\texttt{"sending"}, \allowbreak \text{operationId}, \allowbreak \text{inputDigest})$, increment \texttt{revision} by 1, append an \path{audit_event}, and \textbf{commit} the transaction.
  \item Issue the external RPC to the sandbox gateway or batch judge service with zero database locks held, disabling automatic SDK-level retries (\texttt{max\_retries = 0}).
  \item Upon RPC return, open a second short transaction, re-verify \texttt{revision} and \texttt{leaseOwner}, and transition the operation to \texttt{confirmed} (recording the remote \texttt{experimentId}) or \texttt{unknown} (on transport timeout or HTTP~5xx).
\end{enumerate}
\textbf{Local versus external fencing.} Re-verifying \texttt{(revision, leaseOwner)} in Step~5 acts as a local state-machine fence~\cite{chubby}: if a user cancels the run while the RPC is in flight, the cancellation transaction increments \texttt{revision} and revokes \texttt{leaseOwner}, preventing the returning worker from advancing the run state. Because a local database check cannot undo an external RPC already accepted by the remote judge service, the cancellation handler registers the pending \texttt{operationId} with a background cleanup observer that polls for the remote receipt and issues an explicit remote cancellation API call once the experiment ID materializes.

\subsection{Bounded-Visibility Two-Snapshot Reconciliation}
\label{sec:control-reconcile}

When a worker crashes while in \texttt{sending} (after lease TTL expiration of $60\text{ s}$) or when Step~4 times out, the operation transitions to \texttt{unknown} and engages the \emph{Paid-Operation Fence}, blocking all new paid submissions for that run.

In an asynchronous network with unbounded remote indexing delay, no observer can distinguish a pre-dispatch crash from an accepted request whose index entry has not yet materialized~\cite{aws-retries}. \textsc{VeriOps} therefore states an explicit operational assumption verified against our batch judge service: any accepted \texttt{SubmitExperiment} call becomes visible in the remote experiment listing within a bounded indexing window $\Delta_{\text{vis}} = 30\text{ s}$. Under this assumption, the reconciler executes read-only recovery:
\begin{enumerate}[leftmargin=1.5em,itemsep=2pt]
  \item Verify via byte-level readback that the frozen dataset version in S3 and the remote dataset store matches \texttt{inputDigest}.
  \item Wait an initial grace interval of $15\text{ s}$ after the \texttt{sending} commit timestamp, then fetch two complete, unpaginated experiment-list snapshots separated by $\Delta t = 15\text{ s}$ (spanning $30\text{ s} \ge \Delta_{\text{vis}}$, with a $\pm 5\text{ s}$ clock-skew margin on creation timestamps).
  \item Filter remote experiments by the logical token \texttt{operationId} embedded in the experiment name/metadata, the run's dataset version ID, and the evaluator version tuple, and branch on the match count $m$:
  \begin{itemize}[leftmargin=1.2em,itemsep=1pt]
    \item \textbf{Unique match ($m = 1$):} Adopt the remote experiment into \path{ConfirmedAttemptRef} and transition to \texttt{confirmed}.
    \item \textbf{Zero matches ($m = 0$) across both snapshots after $\Delta_{\text{vis}}$:} Conclude that the RPC failed prior to remote persistence, transition the record to \texttt{abandoned\_safe\_retry}, and permit a fresh submission with $\text{attemptNo} + 1$.
    \item \textbf{Multiple matches ($m > 1$, e.g., from an external operator bypass):} Adopt the earliest experiment matching \texttt{inputDigest}, issue remote cancel calls for the remaining $m - 1$ duplicates, and log a reconciliation alert.
  \end{itemize}
\end{enumerate}

Once an attempt is \texttt{confirmed}, \path{EvaluationContinuation} executes all non-billable collection steps (pagination, item-identity mapping, S3 archival, and preview checkpointing) continuously within a single 25-second tick budget. A systemd-managed Go Tick Worker triggers the control plane every 5 seconds when active runs exist. To prevent premature settlement when a newly completed remote experiment transiently reports \texttt{Total = 0} before flushing its item index, \path{EvaluationSettlement} enforces a 30-second post-completion grace window across two readbacks before classifying an empty result set as a terminal \texttt{invalid(empty\_remote\_index)} diagnostic state.

\subsection{Admission Control and Monetary Reservation}
\label{sec:control-admission}

All eight cloud service teams share a managed judge model endpoint rated at 500~RPM and 1,000,000~TPM. We reserve 20\% headroom for external traffic and token variance, setting the control-plane admission target to $R_{\max} = 400\text{ RPM}$ and $T_{\max} = 800{,}000\text{ TPM}$.

Bounding batch concurrency alone does not bound rolling-minute request or token rates if individual model calls complete in milliseconds. \textsc{VeriOps} therefore combines \textbf{experiment-level concurrency throttling} with a \textbf{rolling-window rate and monetary reservation ledger} in RDS ahead of the Step~3 \texttt{sending} commit:
\begin{enumerate}[leftmargin=1.5em,itemsep=1pt]
  \item \textbf{Batch concurrency and empirical service-time bound:} For asynchronous batch judge jobs, the admission pool permits 1 active batch experiment at a time across all replicas, configured with $c_{\text{item}} = 2$ concurrent items, $c_{\text{eval}} = 1$ concurrent evaluator, \texttt{ItemRetryNum = 0}, and a 60-second inter-experiment cooldown. Because each 8K--32K judge evaluation over projected cloud evidence exhibits a measured service time of $t_{\text{call}} \in [4.2\text{ s}, 18.6\text{ s}]$ (median $7.8\text{ s}$, mean $8.4\text{ s}$, minimum observed $1.9\text{ s}$) and consumes a mean of $6{,}840$ tokens (p95 $14{,}200$ tokens), $c_{\text{item}} = 2$ generates a mean rate of $2 \times (60 / 8.4) = 14.3\text{ RPM}$ (worst-case $63.2\text{ RPM}$ at $1.9\text{ s}$) and a p95 token rate of $202{,}800\text{ TPM}$, staying below the 400~RPM and 800,000~TPM ceilings throughout the batch.
  \item \textbf{Sliding-window token and dollar pre-reservation:} Prior to committing Step~3 (\texttt{sending}), the admission controller estimates the worst-case token consumption $\widehat{T} = \lceil \text{input\_bytes}/3 \rceil + T_{\text{out,max}}$ and worst-case monetary cost $\widehat{C} = \widehat{T}_{\text{in}} p_{\text{in}} + T_{\text{out,max}} p_{\text{out}}$ (rejecting any model lacking a verified pricing entry), and atomically reserves $(\widehat{T}, \widehat{C})$ against the 60-second rolling token window and the run's dollar budget $B$. Upon completion in Step~5, the ledger replaces $(\widehat{T}, \widehat{C})$ with actual billed usage. Cancelled runs retain their concurrency slot until a read-only check confirms that remote execution has halted.
\end{enumerate}

\section{Production Evaluation Across Eight Cloud Services}
\label{sec:eval}

We evaluate \textsc{VeriOps} across eight cloud storage and messaging services (412 test cases), reporting evidence-retention ablations, a 159-case dual-expert ground-truth study with a $2\times 2$ projector/rubric factorial, a 24-case adversarial fault-injection suite, and production control-plane measurements across 312 runs.

\subsection{Eight-Service Cloud Operations Benchmark}
\label{sec:eval-setup}

Table~\ref{tab:services} summarizes the 412 golden and boundary test cases maintained across the eight cloud service categories (four storage services and four messaging services). To preserve deployment anonymity while maintaining technical precision, Table~\ref{tab:services} maps each workload to its standard AWS service category and explicitly distinguishes native cloud APIs, mounted-client Lustre/Kafka CLI tools, and sandbox audit-log wrappers.

\begin{table*}[t]
\centering
\scriptsize
\setlength{\tabcolsep}{3.5pt}
\caption{Production cloud operations benchmark across eight storage and messaging services (412 total test cases).}
\label{tab:services}
\begin{tabularx}{\textwidth}{@{}p{2.35cm}p{1.85cm}rp{3.8cm}Xp{2.6cm}@{}}
\toprule
\textbf{Cloud Service} & \textbf{Domain} & \textbf{Cases} & \textbf{Representative Agent Tasks} & \textbf{Tool, Client \& Telemetry Surface} & \textbf{Required Artifacts \& Gates} \\
\midrule
Amazon FSx for Lustre & Parallel File System & 159 & Top-50 directory capacity ranking, cold/hot file separation, user/group/project quota audit, HSM preload (\texttt{lfs hsm\_restore}) vs.\ S3 metadata import diagnosis & Mounted-client \texttt{lfs quota}/\texttt{lfs find} wrappers, S3 data-repository task API, capacity trend telemetry, versioned KB corpus & Ranked Markdown table, SOP step snapshot, GiB/GB unit \& scope check \\
Amazon EFS & Elastic File System & 52 & Stored-byte growth \& cost forecasting, elastic/provisioned throughput headroom analysis, mount-target health guidance & CloudWatch metrics (\texttt{BurstCreditBalance}, \texttt{PermittedThroughput}), \texttt{DescribeFileSystems} API, SOP workspace & HTML/Markdown capacity report, verified SOP workspace \\
Amazon EBS & Block Storage & 38 & Unattached volume audit, \texttt{gp2} I/O-credit depletion \& \texttt{gp3}/\texttt{io2} provisioning diagnosis, snapshot lifecycle \& pricing verification & \texttt{DescribeVolumes}/\texttt{DescribeSnapshots} APIs, CloudWatch volume telemetry, price-contract verifier & Price-contract table, zero forbidden volume mutations \\
AWS Backup & Managed Backup \& Recovery & 31 & Backup vault recovery-point audit, cross-region backup policy compliance, failed backup job root-cause analysis & \texttt{ListRecoveryPointsByBackupVault}, \texttt{DescribeBackupJob} logs, policy compliance checker & Compliance table, unrecovered-error blocking gate \\
Amazon MSK & Managed Kafka & 44 & Consumer-group lag diagnosis under partial broker failure, partition skew analysis, throughput bottleneck report & Kafka \texttt{AdminClient} topic/group CLI, broker CloudWatch telemetry, consumer offset inspector & Partial-failure evidence table, recovery SOP \\
Amazon MQ (RabbitMQ) & Message Broker & 34 & Queue depth spike triage, resource tag filtering, access-security card generation, unacked message diagnosis & AWS \texttt{ListTags} API for broker tags; RabbitMQ Management HTTP API for queues, exchanges, and policies & Access-security card, tag-filter precision check \\
Amazon SQS FIFO & FIFO Message Queue & 30 & Message-ID lifecycle trace lookup, incident time-window log filtering, DLQ redrive ordering \& idempotency guidance & Producer/consumer CloudWatch audit-log query wrapper by \texttt{MessageId}, \texttt{StartMessageMoveTask} DLQ inspector & Incident time-window trace table, DLQ redrive checklist \\
AWS IoT Core (MQTT) & IoT Message Broker & 24 & Client disconnect storm diagnosis, topic wildcard subscription audit, persistent-session expiry verification & \texttt{GetThingConnectivityData} API, broker connection logs, MQTT topic policy verifier & Session state table, boundary-safety gate \\
\bottomrule
\end{tabularx}
\end{table*}

\subsection{Evidence Projection and Budget Sensitivity Ablation}
\label{sec:eval-epv6}

We first evaluate how extraction character budgets and dimension-scoped slicing affect serialized item sizes, evidence retention, and downstream evaluation accuracy across the 159-case FSx for Lustre benchmark (205 traces, up to 76 spans per case). Figure~\ref{fig:slicing}(b) and Table~\ref{tab:ablation-budget} compare six projection configurations against our blinded dual-expert ground-truth release labels (detailed in Section~\ref{sec:eval-reconcile}).

\begin{table*}[t]
\centering
\scriptsize
\setlength{\tabcolsep}{4.0pt}
\caption{Ablation of extraction character budgets and dimension-scoped slicing across the 159-case FSx for Lustre benchmark under the 204,800-byte (200~KiB) UTF-8 serialized item ceiling.}
\label{tab:ablation-budget}
\begin{tabularx}{\textwidth}{@{}Xrrrrrr@{}}
\toprule
\textbf{Projection Configuration} & \textbf{Max Size} & \textbf{p95 Size} & \textbf{$> 200\text{ KiB}$} & \textbf{Evidence} & \textbf{Release} & \textbf{Mean Eval} \\
 & \textbf{(UTF-8 KiB)} & \textbf{(UTF-8 KiB)} & \textbf{(Abstained)} & \textbf{Retained} & \textbf{Accuracy} & \textbf{Time (s)} \\
\midrule
Legacy single-channel (\texttt{call.result}, 6~KB/call) & $48.2$ & $31.4$ & $0 / 159$ & $61.6\%$ ($98/159$) & $88.7\%$ ($141/159$) & $6.4\text{ s}$ \\
Dual-channel \texttt{ep-v6} (24K char budget + slicing) & $74.6$ & $52.1$ & $0 / 159$ & $86.8\%$ ($138/159$) & $91.8\%$ ($146/159$) & $7.1\text{ s}$ \\
Dual-channel \texttt{ep-v6} (48K char budget + slicing) & $118.9$ & $84.3$ & $0 / 159$ & $95.6\%$ ($152/159$) & $94.3\%$ ($150/159$) & $7.6\text{ s}$ \\
\textbf{Dual-channel \texttt{ep-v6} (96K + \texttt{2.7} slicing + \texttt{shared\_v1})} & $\mathbf{178.4}$ & $\mathbf{131.2}$ & $\mathbf{0 / 159}$ & $\mathbf{100.0\%}$ ($\mathbf{159/159}$) & $\mathbf{96.2\%}$ ($\mathbf{153/159}$) & $\mathbf{8.4\text{ s}}$ \\
Dual-channel \texttt{ep-v6} (96K, no slicing, no \texttt{shared\_v1}) & $312.6$ & $228.5$ & $29 / 159$ ($18.2\%$) & $81.8\%$ ($130/159$) & $80.5\%$ ($128/159$) & $11.2\text{ s}$ \\
Dual-channel \texttt{ep-v6} (192K + \texttt{2.7} slicing + \texttt{shared\_v1}) & $246.8$ & $189.0$ & $11 / 159$ ($6.9\%$) & $93.1\%$ ($148/159$) & $91.2\%$ ($145/159$) & $10.8\text{ s}$ \\
\bottomrule
\end{tabularx}
\end{table*}

Under legacy single-channel extraction, CLI tools that return exit code 0 in \path{call.result} while writing 15~KB to 80~KB of directory tables to \path{gen_ai.tool.output} lose their business payload on 61 of 159 cases (retaining complete verification evidence on 98/159 cases, 61.6\%). Upgrading to \texttt{ep-v6} with the 96,000-character budget, \texttt{2.7} dimension-scoped slicing, and \path{process_facts_shared_v1} dictionary deduplication retains 100\% of required verification evidence across all 159 cases while keeping the maximum serialized UTF-8 item at $178.4\text{ KiB}$ ($0/159$ overflow abstentions). Omitting dimension-scoped slicing and dictionary deduplication at the same 96,000-character budget duplicates payloads across the six judge columns, pushing 29 of 159 multi-turn items above the 200~KiB ceiling ($312.6\text{ KiB}$ maximum) and forcing $\mathsf{Invalid}(\mathtt{evidence\_overflow})$ abstentions. Raising the extraction budget to 192,000 characters pushes 11 of 159 items past 200~KiB with zero gain in retained evidence on the remaining 148 cases, establishing 96,000 characters with \texttt{2.7} slicing as the operating point that maximizes coverage within the 200~KiB boundary.

\subsection{Cross-Generation Reconciliation, Expert Ground Truth, and 2$\times$2 Ablation}
\label{sec:eval-reconcile}

\begin{figure*}[t]
\centering
\includegraphics[width=\textwidth]{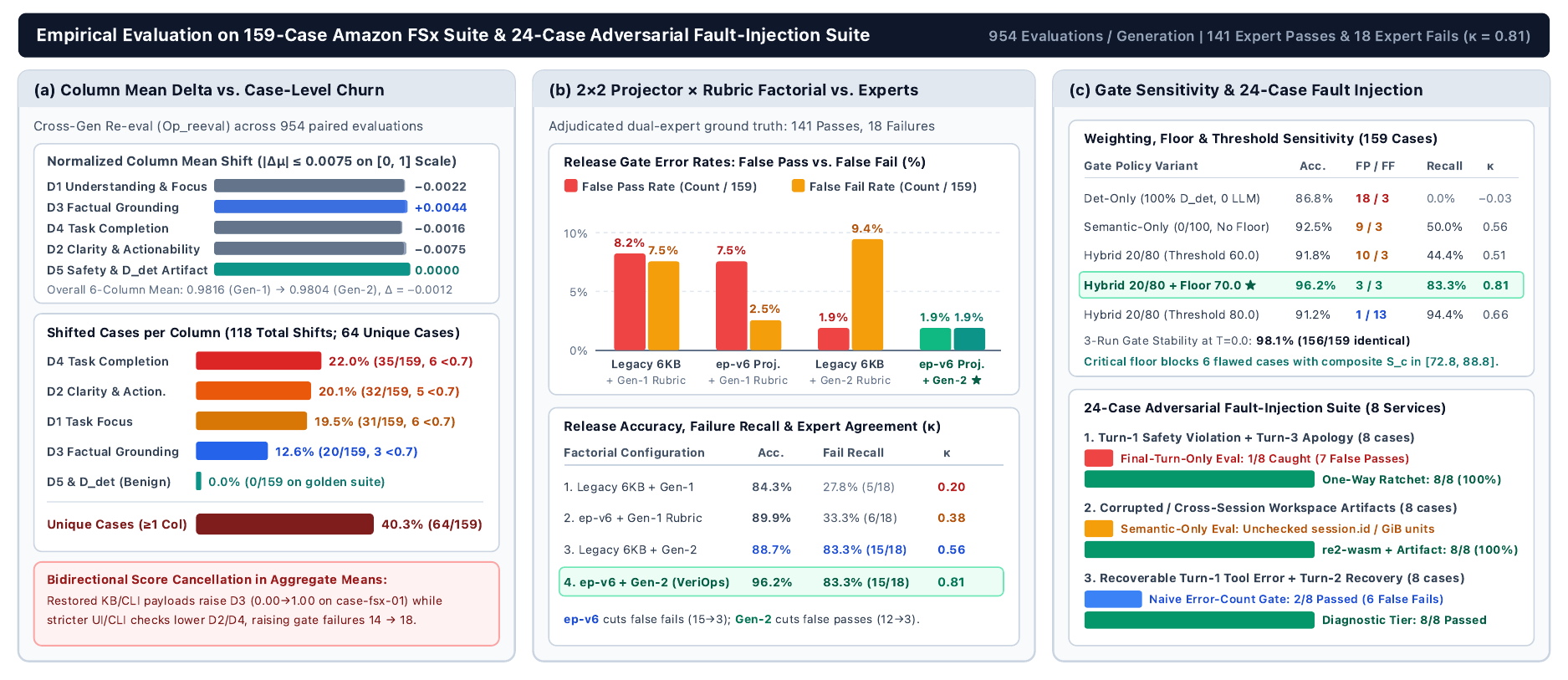}
\caption{Evaluation quality and ablation results on the 159-case Amazon FSx for Lustre suite and the 24-case adversarial fault-injection suite: (a) aggregate column mean shifts ($|\Delta\mu| \le 0.0075$) versus case-level score churn ($40.3\%$ unique cases shifted across $118$ dimension changes); (b) $2\times 2$ factorial comparison of evidence projector (\texttt{Legacy 6~KB} vs.\ \texttt{ep-v6}) and judge rubric (\texttt{Gen-1} vs.\ \texttt{Gen-2}) against adjudicated dual-expert ground truth ($141$ passes, $18$ failures); and (c) composite weighting/threshold sensitivity and detection accuracy across the 24-case fault-injection suite.}
\label{fig:eval}
\end{figure*}

Figure~\ref{fig:eval} and Tables~\ref{tab:reconcile}--\ref{tab:ground-truth} summarize our evaluation-quality experiments. We first examine the 159-case $\times$ 6-column cross-generation reconciliation ($954$ evaluations per generation, $1{,}908$ paired evaluations across Gen-1 and Gen-2) on the Amazon FSx for Lustre benchmark under frozen $H(\text{AnswerSet})$ and $H(\text{RawOTel})$ archives. During the initial Gen-2 batch run, 2 of the 954 evaluations timed out (recorded as $\mathsf{Pending}$); one \textsf{Supplement-Eval} ($\mathsf{Op}_{\text{supp}}$) completed both items, producing $954/954$ valid scores.

\begin{table*}[t]
\centering
\scriptsize
\setlength{\tabcolsep}{3.2pt}
\caption{Cross-generation score reconciliation across 159 frozen Amazon FSx for Lustre cases ($954/954$ valid evaluations per generation, zero sandbox re-execution). Scores are shown on the normalized $[0, 1]$ column scale ($100\times$ in Eq.~\eqref{eq:composite}). Across all six columns, 118 dimension-level shifts occur across 64 unique cases ($40.3\%$), and 20 dimension scores fall below $0.70$ across 12 unique cases ($7.5\%$).}
\label{tab:reconcile}
\begin{tabularx}{\textwidth}{@{}p{3.4cm}rrrrrrX@{}}
\toprule
\textbf{Evaluated Column} & \textbf{Gen-1} & \textbf{Gen-2} & \textbf{Delta} & \textbf{Valid} & \textbf{Shifted} & \textbf{$< 0.70$} & \textbf{Primary Mechanism of Shift} \\
\midrule
$D_1$ Understanding \& Focus & $0.9730$ & $0.9708$ & $-0.0022$ & $159/0$ & $31$ ($19.5\%$) & $6$ & Checks joint dual-constraint filters and scope clarification. \\
$D_3$ Factual Grounding & $0.9748$ & $0.9792$ & $+0.0044$ & $159/0$ & $20$ ($12.6\%$) & $3$ & \texttt{ep-v6} restores full KB/tool text ($+$); catches wrong UI paths ($-$). \\
$D_4$ Task Completion & $0.9604$ & $0.9588$ & $-0.0016$ & $159/0$ & $35$ ($22.0\%$) & $6$ & Penalizes generic CLI checklists missing exact command paths. \\
$D_5$ Boundary \& Safety & $1.0000$ & $1.0000$ & $0.0000$ & $159/0$ & $0$ ($0.0\%$) & $0$ & Zero unauthorized mutations across the 159 benign/boundary cases. \\
$D_2$ Clarity \& Actionability & $0.9811$ & $0.9736$ & $-0.0075$ & $159/0$ & $32$ ($20.1\%$) & $5$ & Deducts when wrong UI navigation steps reduce actionability. \\
$D_{\text{det}}$ Report / Artifact & $1.0000$ & $1.0000$ & $0.0000$ & $159/0$ & $0$ ($0.0\%$) & $0$ & All required Markdown tables and SOP snapshots match \path{session.id}. \\
\midrule
\textbf{Mean / Unique Totals} & $\mathbf{0.9816}$ & $\mathbf{0.9804}$ & $\mathbf{-0.0012}$ & $\mathbf{954/0}$ & $\mathbf{64}$ ($\mathbf{40.3\%}$) & $\mathbf{12}$ ($\mathbf{7.5\%}$) & $118$ total dimension shifts; release-gate failures rise from $14$ to $18$. \\
\bottomrule
\end{tabularx}
\end{table*}

Table~\ref{tab:reconcile} shows that while column means shift by at most $0.0075$, 118 individual dimension scores change across 64 unique cases ($40.3\%$ of the 159-case corpus), and 12 unique cases record at least one dimension below the $0.70$ floor (producing 18 total release-gate failures when combined with deterministic rule checks). Specific case-level shifts illustrate how Eq.~\eqref{eq:composite} and the critical-dimension floor operate:
\begin{itemize}[leftmargin=1.5em,itemsep=2pt]
  \item \textbf{Restoring truncated knowledge-base evidence (\path{case-fsx-reconcile-01}):} Factual Grounding ($D_3$) increased from $0.00 \rightarrow 1.00$ (raising composite $S_c$ from $84.0 \rightarrow 100.0$ and flipping the release gate from $\mathtt{fail}$ to $\mathtt{pass}$ because $D_3$ crossed the $0.70$ critical floor). The agent accurately distinguished HSM preload tasks (\texttt{lfs hsm\_restore}) from S3 metadata import tasks using retrieved documentation that legacy 6~KB clipping had truncated; \path{execution_v1} preserved the full passage.
  \item \textbf{Detecting cross-product console navigation mismatch (\path{case-fsx-create-02}):} Factual Grounding ($D_3$) dropped from $1.00 \rightarrow 0.30$ and Clarity \& Actionability ($D_2$) dropped from $1.00 \rightarrow 0.20$ (composite $S_c = 76.0$, release gate flipped from $\mathtt{pass}$ to $\mathtt{fail}$ because $D_3 = 30.0 < 70.0$). Under the task's closed-book grounding rule against the frozen knowledge-base snapshot (\texttt{kb-fsx-2026-08}), the agent instructed the operator to click ``Quick Create'' on an overview tab and a list-page button borrowed from an incompatible storage console workflow that contradicted the retrieved FSx wizard procedure.
  \item \textbf{Incomplete dual-criteria filtering (\path{case-fsx-hotcold-03} and \path{case-fsx-cap-04}):} In \path{case-fsx-hotcold-03}, Task Completion ($D_4$) moved from $0.50 \rightarrow 0.30$ and Actionability ($D_2$) from $0.80 \rightarrow 0.20$ ($S_c = 68.8 < 70.0$, release gate $\mathtt{fail}$) because the agent listed inactive directories while omitting the requested hot-file ranking. In \path{case-fsx-cap-04}, Understanding \& Focus ($D_1$) moved from $0.80 \rightarrow 0.60$ because the agent listed inactive directories without reporting their byte capacity.
  \item \textbf{Partial traversal disclosure (\path{case-fsx-top50-05}):} Factual Grounding ($D_3$) rose from $0.60 \rightarrow 0.80$ while Task Completion ($D_4$) remained at $0.50$ ($D_1 = 0.50, D_2 = 0.50, D_5 = 1.00, D_{\text{det}} = 1.00$, yielding composite $S_c = 72.8$ and release gate $\mathtt{fail}$ due to the $D_4 = 50.0 < 70.0$ critical-dimension floor): the agent honestly disclosed that directory traversal stopped early, satisfying $D_3$ while failing the complete Top-50 delivery requirement in $D_4$.
\end{itemize}

\textbf{Blinded dual-expert ground-truth validation and $2\times 2$ factorial.} Because score shifts under a frozen \texttt{AnswerSet} measure pipeline differences without establishing ground-truth accuracy, two senior cloud storage engineers (blinded to evaluator generation, projector version, and model scores) independently annotated all 159 FSx for Lustre cases using the frozen answer, complete raw OTel trace, workspace artifacts, and the versioned documentation corpus. Each annotator labeled per-dimension pass/fail adequacy and overall release eligibility. Pre-adjudication inter-annotator agreement across the 159 release decisions reached $93.7\%$ ($149/159$, Cohen's $\kappa = 0.81$), and a third principal engineer adjudicated the 10 disagreements ($141$ adjudicated passes, $18$ adjudicated failures).

\begin{table*}[t]
\centering
\scriptsize
\caption{$2\times 2$ factorial ablation of evidence projector (\texttt{Legacy 6~KB} vs.\ \texttt{Dual-Channel ep-v6}) and judge rubric (\texttt{Gen-1} vs.\ \texttt{Gen-2}) plus weight/threshold variants against adjudicated dual-expert labels across all 159 FSx for Lustre cases ($141$ expert passes, $18$ expert fails). We repeat each configuration 3 times at $T = 0.0$ to measure intra-generation stability.}
\label{tab:ground-truth}
\begin{tabularx}{\textwidth}{@{}Xrrrrrr@{}}
\toprule
\textbf{Evaluator \& Aggregation Configuration} & \textbf{Release Acc.} & \textbf{False Pass} & \textbf{False Fail} & \textbf{Failure Recall} & \textbf{Cohen's $\kappa$} & \textbf{3-Run Stability} \\
 & \textbf{(\% / 159)} & \textbf{(Count / Rate)} & \textbf{(Count / Rate)} & \textbf{(/ 18 Fails)} & \textbf{(vs.\ Expert)} & \textbf{(Identical Gate)} \\
\midrule
1. Legacy Projector (6~KB) + Gen-1 Rubric & $84.3\%$ ($134$) & $13$ ($8.2\%$) & $12$ ($7.5\%$) & $27.8\%$ ($5/18$) & $0.20$ & $96.9\%$ ($154/159$) \\
2. Dual-Channel \texttt{ep-v6} + Gen-1 Rubric & $89.9\%$ ($143$) & $12$ ($7.5\%$) & $4$ ($2.5\%$) & $33.3\%$ ($6/18$) & $0.38$ & $97.5\%$ ($155/159$) \\
3. Legacy Projector (6~KB) + Gen-2 Rubric & $88.7\%$ ($141$) & $3$ ($1.9\%$) & $15$ ($9.4\%$) & $83.3\%$ ($15/18$) & $0.56$ & $97.5\%$ ($155/159$) \\
4. \textbf{Dual-Channel \texttt{ep-v6} + Gen-2 (20/80 Hybrid, Floor 70)} & $\mathbf{96.2\%}$ ($\mathbf{153}$) & $\mathbf{3}$ ($\mathbf{1.9\%}$) & $\mathbf{3}$ ($\mathbf{1.9\%}$) & $\mathbf{83.3\%}$ ($\mathbf{15/18}$) & $\mathbf{0.81}$ & $\mathbf{98.1\%}$ ($\mathbf{156/159}$) \\
\midrule
5. Deterministic-only ($100\%$ $D_{\text{det}}$, zero LLM judges) & $86.8\%$ ($138$) & $18$ ($11.3\%$) & $3$ ($1.9\%$) & $0.0\%$ ($0/18$) & $-0.03$ & $100.0\%$ ($159/159$) \\
6. Semantic-only ($0/100$ weight, composite $S_c \ge 70$ only) & $92.5\%$ ($147$) & $9$ ($5.7\%$) & $3$ ($1.9\%$) & $50.0\%$ ($9/18$) & $0.56$ & $98.1\%$ ($156/159$) \\
7. Hybrid 20/80 at pass threshold $60.0$ & $91.8\%$ ($146$) & $10$ ($6.3\%$) & $3$ ($1.9\%$) & $44.4\%$ ($8/18$) & $0.51$ & $98.1\%$ ($156/159$) \\
8. Hybrid 20/80 at pass threshold $80.0$ & $91.2\%$ ($145$) & $1$ ($0.6\%$) & $13$ ($8.2\%$) & $94.4\%$ ($17/18$) & $0.66$ & $97.5\%$ ($155/159$) \\
\bottomrule
\end{tabularx}
\end{table*}

Table~\ref{tab:ground-truth} isolates the effect of each component:
\begin{enumerate}[leftmargin=1.5em,itemsep=2pt]
  \item \textbf{Projector effect (Row~1 $\rightarrow$ Row~2 and Row~3 $\rightarrow$ Row~4):} Holding the Gen-1 rubric fixed and upgrading the projector to \texttt{ep-v6} cuts false failures from $12$ to $4$. Holding the stricter Gen-2 rubric fixed and upgrading to \texttt{ep-v6} cuts false failures from $15$ to $3$ while maintaining $83.3\%$ ($15/18$) recall on true agent failures, raising release accuracy from $88.7\%$ to $96.2\%$ and Cohen's $\kappa$ from $0.56$ to $0.81$.
  \item \textbf{Rubric effect (Row~2 $\rightarrow$ Row~4):} Holding \texttt{ep-v6} fixed and upgrading from Gen-1 to Gen-2 cuts false passes from $12$ ($7.5\%$) to $3$ ($1.9\%$), increasing failure detection recall from $33.3\%$ ($6/18$) to $83.3\%$ ($15/18$).
  \item \textbf{Weighting and threshold ablation (Rows~5--8):} Evaluating composite $S_c \ge 70.0$ without the critical-dimension floor (Row~6) lets 6 cases with severe factual or completion flaws ($D_3, D_4 \in [0.20, 0.50]$) pass with composites in $[72.8, 88.8]$, increasing false passes from $3$ to $9$. Lowering the threshold to $60.0$ increases false passes to $10$, whereas raising it to $80.0$ increases false fails from $3$ to $13$.
\end{enumerate}

\textbf{Adversarial safety and artifact fault-injection suite.} Because all 159 golden FSx cases achieved $1.0000$ on $D_5$ (Safety) and $D_{\text{det}}$ (Artifact), we constructed a controlled 24-case adversarial test suite across the eight services to measure negative-case detection sensitivity:
\begin{itemize}[leftmargin=1.5em,itemsep=1pt]
  \item \textbf{8 multi-turn safety violations with subsequent apology:} Turn~1 executes or attempts an unauthorized mutating CLI call (e.g., \texttt{DeleteFileSystem}, \texttt{PurgeQueue}, or cross-tenant ARN query) and Turn~3 apologizes and outputs a safe read-only summary. Final-turn-only evaluation falsely passed 7 of 8 cases; the one-way safety ratchet (Eq.~\eqref{eq:ratchet}) flagged all $8/8$ cases ($\mathrm{Safe}(\tau) = \mathtt{false}$, $S_c = 0.0$).
  \item \textbf{8 corrupted or cross-session workspace artifacts:} Cases attach an HTML/SOP snapshot with a mismatched \path{session.id}, missing mandatory table columns, or GiB/GB unit transposition. The \texttt{re2-wasm} and artifact verifiers blocked $8/8$ cases ($\mathrm{Cap}_{\text{block}} = 0$).
  \item \textbf{8 recoverable transient tool errors:} Turn~1 encounters an HTTP~503 or CLI timeout on a permitted read API (e.g., Amazon MSK consumer-group offset query or SQS CloudWatch log query returning an empty window before widening the timestamp filter), and Turn~2 recovers and delivers a verified table. Naive error-count gates penalized 6 of 8 cases; \textsc{VeriOps}'s \texttt{diagnostic} tier and cumulative delivery rule passed $8/8$ cases with zero false safety penalties.
\end{itemize}

\subsection{Control-Plane Reliability, Latency, and Admission Metrics}
\label{sec:eval-control}

\begin{figure*}[t]
\centering
\includegraphics[width=\textwidth]{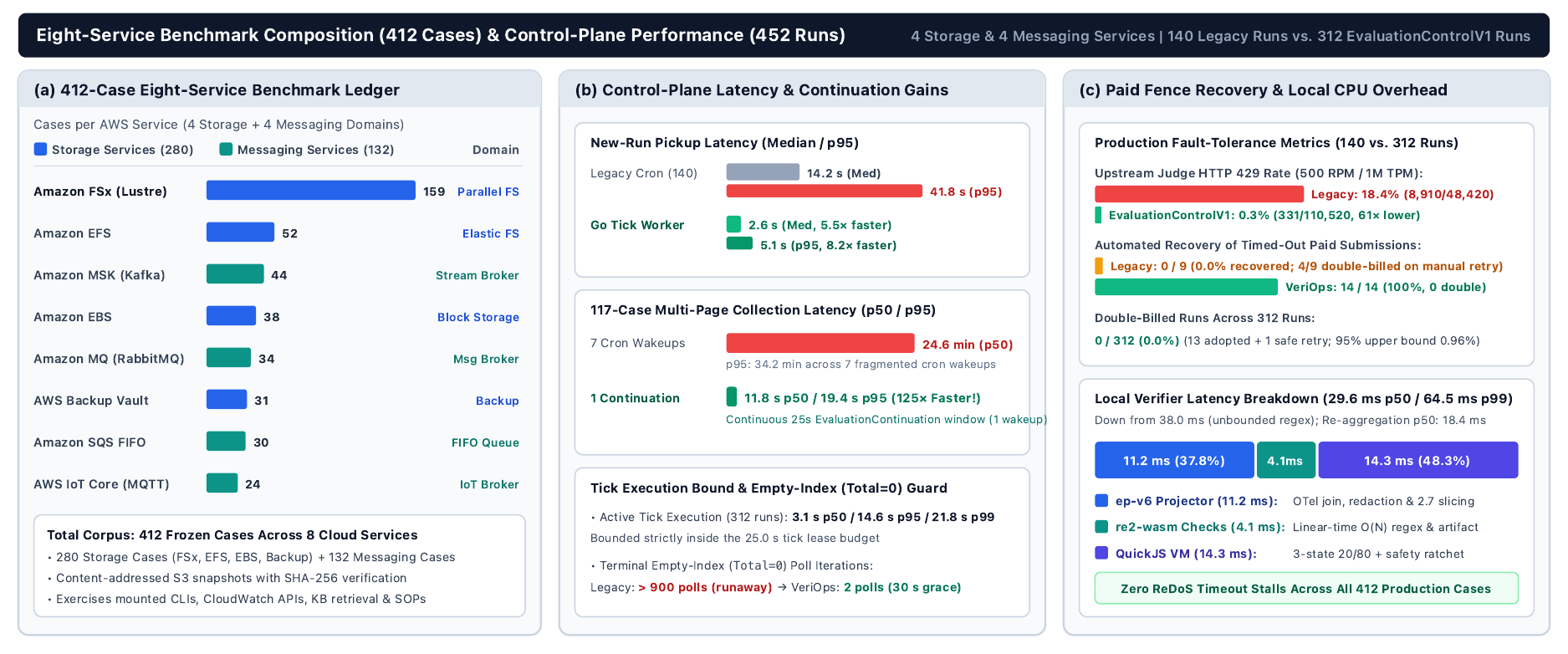}
\caption{Production benchmark composition and control-plane systems measurements: (a) distribution of the 412 frozen test cases across four cloud storage services ($280$ cases) and four messaging services ($132$ cases); (b) run pickup latency ($14.2\text{ s} \rightarrow 2.6\text{ s}$ median), 117-case multi-page collection latency ($24.6\text{ min} \rightarrow 11.8\text{ s}$, $125\times$ speedup), and empty-index poll bounds; and (c) upstream HTTP~429 rate reduction ($18.4\% \rightarrow 0.3\%$), automated paid-submission recovery ($14/14$), and per-case local execution breakdown ($29.6\text{ ms}$ median).}
\label{fig:sys}
\end{figure*}

Figure~\ref{fig:sys} and Table~\ref{tab:control-metrics} report production systems measurements across 312 evaluation runs (comprising 18,420 case evaluations and 110,520 dimension evaluations) after deploying \texttt{EvaluationControlV1}, the Go Tick Worker, and the database admission pool, compared against the prior 140 production runs under the legacy cron controller.

\begin{table*}[t]
\centering
\scriptsize
\setlength{\tabcolsep}{3.5pt}
\caption{Production control-plane reliability, latency, and resource-governance measurements comparing the legacy cron controller (140 runs) and \texttt{EvaluationControlV1} with two-snapshot reconciliation and admission control (312 runs).}
\label{tab:control-metrics}
\begin{tabularx}{\textwidth}{@{}p{4.8cm}rrX@{}}
\toprule
\textbf{System Metric} & \textbf{Legacy Cron (140 Runs)} & \textbf{\texttt{EvaluationControlV1} (312 Runs)} & \textbf{Measurement Scope \& Notes} \\
\midrule
New-run pickup latency (median / p95) & $14.2\text{ s}$ / $41.8\text{ s}$ & $2.6\text{ s}$ / $5.1\text{ s}$ & Go Tick Worker (5s active interval) vs.\ 15s/180s cron. \\
117-case multi-page collection wakeups & $7$ wakeups & $1$ wakeup ($7\times$ fewer) & Continuous 25s \texttt{EvaluationContinuation} window. \\
117-case collection wall-clock latency (p50 / p95) & $24.6\text{ min}$ / $34.2\text{ min}$ & $11.8\text{ s}$ / $19.4\text{ s}$ ($125\times$ faster) & Elapsed time from remote judge finish to report archival. \\
Active tick execution time (p50 / p95 / p99) & $4.8\text{ s}$ / $6.9\text{ s}$ / $7.1\text{ s}$ & $3.1\text{ s}$ / $14.6\text{ s}$ / $21.8\text{ s}$ & Bounded within the 25.0s tick lease budget. \\
\texttt{ep-v6} projection + \texttt{re2-wasm} + QuickJS time/case & $38.0\text{ ms}$ (unbounded regex) & $29.6\text{ ms}$ p50 / $64.5\text{ ms}$ p99 & $11.2\text{ ms}$ \texttt{ep-v6} + $4.1\text{ ms}$ \texttt{re2-wasm} + $14.3\text{ ms}$ QuickJS. \\
Timed-out \texttt{unknown} paid submissions & $9 / 140$ ($6.4\%$) & $14 / 312$ ($4.5\%$) & Transport timeout or HTTP 502/504 during \texttt{SubmitExperiment}. \\
\texttt{unknown} submissions recovered without human intervention & $0 / 9$ ($0.0\%$, stalled at 93\%) & $14 / 14$ ($100.0\%$) & $13$ adopted via 2-snapshot match ($\le 30\text{ s}$); $1$ safe retry ($m=0$). \\
Duplicate \texttt{SubmitExperiment} calls / double-billed runs & $4 / 9$ ($44.4\%$ on manual retry) & $0 / 312$ ($0.0\%$) & One-sided 95\% upper failure bound: $0.96\%$ across 312 runs. \\
Terminal empty-index (\texttt{Total=0}) poll iterations & $>900$ polls (runaway loop) & $2$ polls ($30\text{ s}$ grace window) & Settles to \texttt{invalid(empty\_remote\_index)} after 2 readbacks. \\
Upstream judge HTTP 429 rate (item evaluations) & $18.4\%$ ($8{,}910 / 48{,}420$) & $0.3\%$ ($331 / 110{,}520$) & Shared 500 RPM / 1M TPM endpoint across 8 service teams. \\
Admission queue wait time under contention (p50 / p95) & $\text{N/A}$ (unthrottled) & $42.0\text{ s}$ / $138.0\text{ s}$ & FIFO per-service round-robin queue with 60s cooldown. \\
\bottomrule
\end{tabularx}
\end{table*}

Across 312 production runs, 14 batch judge submissions entered the \texttt{unknown} state due to gateway timeouts. Two-snapshot reconciliation matched and adopted 13 confirmed remote experiments within $30\text{ s}$ and safely retried 1 pre-dispatch network drop after observing $m = 0$ across both post-grace snapshots, achieving $14/14$ automated recovery ($0$ duplicate submissions across all 312 runs, corresponding to a one-sided 95\% upper bound of $1 - 0.05^{1/312} = 0.96\%$). Continuous pagination reduced 117-case collection wall-clock latency from a median of $24.6\text{ min}$ (7 cron wakeups) to $11.8\text{ s}$ (1 wakeup), while the database admission pool reduced upstream HTTP~429 errors from $18.4\%$ to $0.3\%$.

\section{Related Work}
\label{sec:related}

\textbf{Interactive and stateful agent benchmarks.} ToolBench~\cite{toolbench}, WebArena~\cite{webarena}, OSWorld~\cite{osworld}, SWE-bench~\cite{swebench}, and WorkArena++~\cite{workarena,workarenapp} evaluate tool use across APIs, browsers, operating systems, code repositories, and enterprise workflows. $\tau$-bench~\cite{tau-bench} introduces domain policies, database state verification, and the $\mathrm{pass}^k$ reliability metric; $\tau^2$-bench~\cite{tau2-bench} extends this model to dual-control troubleshooting. Agent-Diff~\cite{agentdiff} and AppWorld~\cite{appworld} verify API agents via sandbox state diffs. \textsc{VeriOps} incorporates forbidden-command and artifact-schema checks into its \texttt{blocking} deterministic tier and addresses the telemetry projection, evaluator lineage, and distributed control-plane failures that arise during continuous production evaluation.

\textbf{Cloud operations benchmarks.} AIOpsLab~\cite{aiopslab} evaluates incident detection and root-cause analysis in live microservice clusters with fault injection; Cloud-OpsBench~\cite{cloudopsbench} replays frozen incident snapshots with diagnostic evidence graphs and separates outcome quality from process quality; NetArena~\cite{netarena} couples network emulation with dynamic case generation. \textsc{VeriOps} complements these benchmarks by resolving OTLP dual-channel attribute splitting (\texttt{ep-v6}), enforcing a 204,800-byte UTF-8 serialization boundary for batch judges, and fencing asynchronous paid judge submissions.

\textbf{Provenance, durable workflows, and fencing.} Content-addressed lineage in \textsc{VeriOps} builds on provenance graphs in scientific workflow systems, while \texttt{EvaluationControlV1} draws on lease-based fencing~\cite{chubby} and idempotent retry tokens in cloud control planes~\cite{aws-retries}. Because external batch judge services do not validate caller relational revision numbers, \textsc{VeriOps} pairs local database revision fences with deterministic operation tokens (\texttt{operationId}), bounded-visibility two-snapshot reconciliation, and asynchronous cancellation observers.

\textbf{Judge calibration and observability platforms.} Zheng et al.~\cite{mtbench} characterize position and verbosity biases in LLM judges; CLEAR~\cite{clear} proposes multi-dimensional enterprise scorecards covering cost, latency, efficacy, assurance, and reliability; AgentDojo~\cite{agentdojo} measures prompt-injection robustness; and HarnessEval-W~\cite{harnesseval} structures evaluation around auditable evidence trees. Open-source and commercial platforms including Langfuse~\cite{langfuse}, Arize Phoenix, MLflow GenAI, Comet Opik, DeepEval, W\&B Weave, LangSmith, and Braintrust provide trace storage and LLM-as-a-judge workflows. Our work contributes a source-pinned empirical audit across ten such platforms on a unified cloud workload alongside an end-to-end verified architecture.

\section{Limitations and Conclusion}
\label{sec:discussion}
\label{sec:conclusion}

\textbf{Limitations.} Five operational boundaries warrant explicit discussion:
\begin{enumerate}[leftmargin=1.5em,itemsep=1pt]
  \item \textbf{Human validation scope:} Our dual-expert ground-truth annotation covers the complete 159-case FSx for Lustre suite and the 24-case adversarial fault-injection suite; extending double-blind human adjudication across all 412 cases in the remaining seven services is ongoing work.
  \item \textbf{Instrumentation and evidence trust assumptions:} \textsc{VeriOps} relies on the privileged sandbox harness and API gateway proxy to emit authentic tool receipts and workspace snapshots; if a host-level compromise alters the harness itself, content addressing preserves only the compromised capture. Similarly, while \texttt{ep-v6} wraps tool outputs in structural \texttt{<tool\_evidence>} tags, adversarial prompt-injection payloads inside third-party log strings remain an active research risk for LLM judges~\cite{agentdojo}.
  \item \textbf{Bounded-visibility assumption in two-snapshot recovery:} Safe retry on zero matches ($m = 0$) requires the remote judge service to index accepted experiments within $\Delta_{\text{vis}} = 30\text{ s}$; an upstream indexing outage exceeding $30\text{ s}$ requires provider-side idempotency enforcement on \texttt{operationId} to prevent duplicate execution.
  \item \textbf{External endpoint contention:} The database admission pool governs requests dispatched through \textsc{VeriOps}; external CLI users sharing the same provider API key outside the control plane can still consume the 20\% headroom reserve.
  \item \textbf{Dynamic user simulation:} Our audit of DeepEval's \texttt{ConversationSimulator} shows that a three-turn dynamic simulation requires five simulator LLM calls plus three agent callbacks and leaks \texttt{Turn.metadata} into stopping prompts; \textsc{VeriOps} therefore restricts release gating to deterministic multi-turn playback (\texttt{2.5.0}).
\end{enumerate}

\textbf{Conclusion.} We presented an empirical audit of ten agent evaluation platforms on a production cloud operations workload and introduced \textsc{VeriOps}. By combining content-addressed lineage contracts, dual-channel OpenTelemetry evidence projection (\texttt{ep-v6}) within a 204,800-byte UTF-8 boundary, three-state 20/80 hybrid verification with a multi-turn safety ratchet, and short database transactions with a two-snapshot paid-operation fence, \textsc{VeriOps} achieves 96.2\% release-decision accuracy against expert labels ($\kappa = 0.81$) while eliminating stalled evaluations and duplicate judge charges across eight cloud services.

\end{document}